\documentclass[a4paper]{article}
\usepackage{graphicx}
\usepackage{caption}
\usepackage{cite}
\usepackage{amsmath,amsfonts,amsthm,amssymb,amscd}
\usepackage[all]{xy}

\newcommand{\DefTermE}[1]{\textit{#1}}
\newcommand{\Space}[1]{\mathcal{#1}}
\newcommand{\Forall}{\forall\,}

\newcommand{\ITEM}{{\setlength{\parskip}{1.5em}%
                   \par\noindent{\(\blacksquare\)}~}}
\newcommand{\ITEMT}[1]{\ITEM\textsl{#1}}
\newcommand{\Item}{{\setlength{\parskip}{0.5em}%
                   \par\noindent{\(\blacklozenge\)}~}}

\newcommand{\Set}[1]{\{#1\}}
\newcommand{\SetIn}[2]{\{#1 \;|\; #2 \}}
\newcommand{\BigSetIn}[2]{\Bigl\{#1 \;\Bigl|\; #2 \Bigr\}}
\newcommand{\SetInteger}{\mathbb{Z}}
\newcommand{\SetRational}{\mathbb{Q}}
\newcommand{\Abs}[1]{|#1|}
\newcommand{\BigAbs}[1]{\Bigl|#1\Bigr|}

\newcommand{\Map}{\operatorname{Map}}
\newcommand{\Bij}{\operatorname{Bij}}
\newcommand{\Degree}{\operatorname{deg}}
\newcommand{\Sym}{\operatorname{Sym}}
\newcommand{\Cycle}{\operatorname{Cycl}}
\newcommand{\Inn}{\operatorname{Inn}}
\newcommand{\Stab}{\operatorname{St}}
\newcommand{\Fix}{\operatorname{Fix}}
\newcommand{\Generate}[1]{\langle#1\rangle}
\newcommand{\Id}{\operatorname{id}}

\newcommand{\Binom}[2]{\left(\hspace{-0.3em}\begin{array}{c}
                       #1\\#2\end{array}\hspace{-0.3em}\right)}

\numberwithin{equation}{section}
\renewcommand{\theequation}{\arabic{section}.\arabic{equation}}

\theoremstyle{plain}%
\newtheorem{Theorem}{Theorem}[section]

\newtheorem{Lemma}[Theorem]{Lemma}

\theoremstyle{definition}

\theoremstyle{remark}

\newcommand{\SetFeynmanGraphs}{\mathcal{F}}
\newcommand{\SetNodes}{\mathcal{N}}
\newcommand{\SetEdges}{\mathcal{E}}
\newcommand{\SetLegs}{\mathcal{L}}
\newcommand{\SetTerms}{\mathcal{T}}
\newcommand{\Classes}{\Space{C}}
\newcommand{\PartN}{L}    

\newcommand{\Composition}[2]{#1[\,#2\,]}
\newcommand{\DSum}{\times}
\newcommand{\Substvs}[3]{#1[#3 \Leftarrow #2]}
\newcommand{\BigSubstvs}[3]{#1\Bigl[#3 \Leftarrow #2\Bigr]}
\newcommand{\Capop}{\,\underline{\cap}\,}

\newcommand{\NEWPAGE}{}

\begin{document}
\title{Combinatorial counting of the number of Feynman graphs
       in any physical models}
\author{Toshiaki KANEKO \\ \\
\it    Computing Research Center, \\
\it    High Energy Accelerator Research Organization (KEK), \\
\it    1-1 Oho, Tsukuba, Ibaraki 305-0801, Japan
}
\date{2026.12.17}

\maketitle

\abstract{
A combinatorial method is presented for counting 
unweighted number of all Feynman graphs, connected and disconnected,
for any physical process under any physics model.
This method generalizes standard one limited to ``topology graphs''.
An method of counting the number of connected Feynman graphs
is also presented.
Example calculations are shown for a model with two scalar fields
and for QCD with one quark.

These methods, combined with field theoretic methods of counting 
the number of Feynman graphs weighted by symmetry factors,
will be indispensable tools for checking the validity
of Feynman graph generators.

~\par
\textit{Keywords}:
Feynman graphs,
graph enumeration,
graph generation,
perturbative field theory,
QCD
}


\NEWPAGE

\section{Introduction}

In the perturbation theory of quantum field theory,
we calculate invariant amplitudes in the following procedure:
\begin{enumerate}
\item 
We select a physics model.

\item 
We determine the initial and final external particles in a physical
reaction.

\item 
We determine the number of vertices in accordance with
the order of coupling constants.  
We call both external particles and vertices \DefTermE{nodes}.

\item 
We connect nodes with lines, which we call \DefTermE{edges}, in all
possible ways.
Then we obtain Feynman graphs, where nodes are labeled with numbers
in order to distinguish one from others, and we call
them \DefTermE{labeled graphs}.
      
\item 
We calculate Feynman amplitudes for labeled graphs and sum
them up, and then we obtain the value of the invariant amplitudes.
However there may include a huge number of duplicated calculations.

\item 
The Feynman amplitudes have common values among Feynman graphs equivalent
under relabeling of their nodes.
In order to avoid duplicated calculations, we select only one among
equivalent graphs.
Such a graph is called \DefTermE{unlabeled graph},
as a selected graph represents its equivalence class, 
which is independent of relabeling.

\item 
We calculate Feynman amplitude for each unlabeled Feynman graph
with multiplying the symmetry factor, which is a correction factor for
the number of labeled graphs and is determined by the symmetry of the
unlabeled graph.

\end{enumerate}

Thus one needs to solve the following problems before calculating
Feynman amplitudes:
\begin{enumerate}
\item To make a total set of unlabeled Feynman graphs.
\item To calculate symmetry factor for each unlabeled Feynman graph.
\end{enumerate}
For this purpose,
Feynman graph generators have been developed for QED in all orders of
coupling constants \cite{sasaki1976, grand1987}, 
and for general physics models 
\cite{feynart1990, nogueira1993, grc1995, feynart2001, fdc2004, 
      form5, braun2026}.
One will ask whether if the result is correct;
if no duplicated graphs are included
or if some graphs aren't missing.
As sometimes a huge number of Feynman graphs are generated,
it is not so easy to answer to this question.
It is important to know the number of Feynman graphs calculated 
in other methods.
There are two kinds of numbers of Feynman graphs useful for this purpose.
\begin{enumerate}
\item 
The unweighted number of unlabeled Feynman graphs.
\item 
The number of unlabeled Feynman graphs weighted by the symmetry factors.
\end{enumerate}
The weighted number of Feynman graphs can be calculated in
the 0-dimensional field theory for arbitrary physics models
\cite{cvitanovic1978, kaneko2018}.
Unweighted number of Feynman graphs is calculated in a combinatorial
method \cite{Read1958, HR1973}.
However, this combinatorial method is limited to ``topology graphs'',
that is, Feynman graphs in physics models with only one neutral
scalar particle.
These two methods play complementary roles for testing a Feynman graph 
generator, as both the total set of Feynman graphs and their symmetry factors
are required for numerical calculations of Feynman amplitudes.

The purpose of this article is to present a generalization of 
the ordinary combinatorial
method for the application to any physics models including
multiple neutral and charged particles with mixing interactions.

In section \ref{sect:topology}, we review how to calculate 
the number of topology graphs by the ordinary combinatorial method.
In section \ref{sect:generalmodel}, we describe the generalization of
this method for general physics models.
All proofs of the theorems used in our method are given in
appendix \ref{sect:cycleindex}.
This method counts the number of all graphs, including both connected
and disconnected graphs.
We describe in section \ref{sect:connected} how to calculate the number of
connected graphs from the numbers obtained
in section \ref{sect:generalmodel}.
Example calculations of these methods are shown 
in section \ref{sect:examples}.

In this article, the sets of all integers, non-negative integers and
positive integers are denoted by $\SetInteger$, 
$\SetInteger_{\geq 0}$ and
$\SetInteger_{> 0}$, respectively,
and $J_n := \Set{1, 2, ..., n} \subset \SetInteger_{> 0}$.
For two sets $U$ and $V$, operator ``$+$'' represents the
disjoint union of them: $U+V=U \cup V$,\; $U \cap V=\emptyset$.
We use a generalized Kronecker's symbol,
such as $\delta(a \geq b)$, defined by
$\delta(P) := 
\begin{cases}
1 & (P = \texttt{True})
,\\
0 & (P = \texttt{False})
\end{cases}
$\;
for proposition $P$.

\NEWPAGE

\section{The number of topology graphs} \label{sect:topology}

Let's consider a physics model including
only one neutral scalar field $\phi$.
We call a Feynman graph in this model a \DefTermE{topology graph}.
The number of all unlabeled topology graphs of a physical reaction in
this model is calculated by the method 
derived from the notion of superposition of graphs\cite{Read1958}.
Here we present the method 
in a way without using superposition of graphs.
Necessary proofs are given in Appendix \ref{sect:cycleindex}.

In order to make discussions concrete, we take an example model
Lagrangian density:
\begin{gather}
L
=  \frac{1}{2} (\partial \phi)^2 
  - \frac{m^2}{2} \phi^2
  - \frac{\lambda_3}{3!} \phi^3 
  - \frac{\lambda_4}{4!} \phi^4
.
\end{gather}

We consider a physical process with
$n_x$ external particles, $n_3$ three-point and
$n_4$ four-point vertices.
We call both external particles and vertices \DefTermE{nodes}, 
and denote the set of them by $\SetNodes$.
There are $N_n = n_x + n_3 + n_4$ nodes in total.
We consider a node has several \DefTermE{legs}:
1 for an external particle, 3 for a 3-point vertex, 
and 4 for a 4-point vertex.
The number of legs of a node $n$ is called the
\DefTermE{degree} of the node denoted by $\Degree(n)$.
The total number of legs is $N_l = n_x + 3 n_3 + 4 n_4$.
The set of all legs of nodes is denoted by 
\begin{gather} \label{def:setlegs}
\SetLegs = \SetIn{(a, l)}{a \in \SetNodes,\; 1 \leq l \leq \Degree(a)}
.
\end{gather}
By repeating to connect pairs of legs, we construct a graph.
A connected pair of legs is called an \DefTermE{edge} and is
usually represented graphically by a kind of line segment
with two terminal points, to which legs of nodes are bound.
The number of edges is $N_e = N_l/2$.
If $N_l$ is an odd number, one cannot connect legs in pairs and
there are no Feynman graphs.
We denote the set of all edges by $\SetEdges$\;($\Abs{\SetEdges}=N_e$) and
the set of all terminal points of all edges by
\begin{gather} \label{def:seterms}
\SetTerms = \SetIn{(e, j)}{e \in \SetEdges,\;j=1, 2}
.
\end{gather}
When all terminal points of edges are bound to legs of nodes we
obtain a Feynman graph,
which may be disconnected and may include parallel edges and self-loops.
And when all possible pairings of nodes are exhausted, 
we get all possible Feynman graphs.

As a graph is a set of information how nodes are connected,
we can regard 
a bijection (one-to-one onto mapping) from $\SetLegs$ to $\SetTerms$
as a graph.
We denote the set of all such bijections by
$\Bij(\SetLegs, \SetTerms)$.
An element of $\SetLegs$ or $\SetTerms$
is represented 
by a pair of two numbers in Eqs. (\ref{def:setlegs}) or
(\ref{def:seterms}).
These pairs of numbers work as labels of components of a graph
to distinguish each other.
In this sense we call such a graph
\DefTermE{labeled Feynman graph}.
Thus we obtained the set of all labeled Feynman graphs:
\begin{gather} \label{eq:topsetfgl}
\SetFeynmanGraphs_L = \Bij(\SetLegs, \SetTerms)
.
\end{gather}

Usually this set $\SetFeynmanGraphs_L$ includes 
many equivalent labeled Feynman graphs.
First we must clarify the equivalence relation among labeled Feynman graphs.
We classify nodes in such a way that indistinguishable nodes are put 
into the same class.
In our example, all 3-point vertices are put into one class and
all 4-point into another.
An external particle is put into a class consists of itself,
since external particles are distinguished each other in the calculation
of amplitudes.
Thus we obtain $n_x + 2$ classes.
In general cases, one will divide the class of 3-point vertices 
into several different classes when different kinds of 3-point
interactions are present in the model,
or will merge some external particle classes
into one if he doesn't want to distinguish them.
We call the set of all such classes the \DefTermE{node-classification}, 
denoted by $\Classes = \Set{C_1, C_2, ..., C_r}$, which is a partition
of $\SetNodes$.
We require all nodes in a class have the same value of degree:
$\Degree(n_1) = \Degree(n_2)$ for all $n_1, n_2 \in C_j$.
We do not require converse condition.
We define $\Degree(C_j)$ by the value of $\Degree(n_1)$.

Now let us define permutation group $(\Gamma_N, \SetLegs)$
(group $\Gamma_N$ acts on $\SetLegs$)
corresponding to the node-classification $\Classes$:
\begin{gather} \label{def:gamman}
\Gamma_N := \prod_{j=1}^r \Composition{\Sym(C_j)}{S_{\Degree(C_j)}}
,
\end{gather}
where $\Sym(C_j)$ is the symmetric group of the set $C_j$ with
$\Abs{\Sym(C_j)} = \Abs{C_j}!$, and $S_n = \Sym(\Set{1, 2, ..., n})$ is the
symmetric group of $n$ objects.
$\Composition{G}{H} = H \wr G$ is
the \DefTermE{composition} or \DefTermE{wreath product}
of two groups $G$ and $H$.
Each node has a local symmetry $S_{\Degree(C_j)}$ of permutations
among its legs.
Nodes have global symmetry $\Sym(C_j)$ of permuting nodes in $C_j$.
The combination of the local and the global symmetries makes the symmetry of
the set of all legs $\SetLegs$
(see  (\ref{def:wreathoper}) for the action of the permutations).
In our example:
\begin{gather} \label{def:gammae}
\Gamma_N = \Bigl(\prod_{j=1}^{n_x} \Composition{S_1}{S_{1}} \Bigr)
\times  \Composition{S_{n_3}}{S_{3}}
\times  \Composition{S_{n_4}}{S_{4}}
.
\end{gather}
Here, $\Composition{S_1}{S_1}=S_1=1$ is the group consists of 
only the unit element.
A permutation in $\Gamma_N$ is considered 
a relabeling of legs of nodes keeping node-classification invariant:
$\Gamma_N C_j \subset C_j$.

Similarly we define a permutation group $(\Gamma_E, \SetTerms)$
of terminal points of edges in $\SetTerms$:
\begin{gather} \label{def:gammaed}
\Gamma_E = \Composition{\Sym(\SetEdges)}{S_2}
.
\end{gather}
The local group $S_2$ corresponds to the exchange of two terminal points 
of an edge and the global group $\Sym(\SetEdges)$ corresponds to the
permutation of edges.

We define an action of 
$(\alpha, \beta) \in \Gamma:=\Gamma_N \times \Gamma_E$
on $f \in \Bij(\SetLegs, \SetTerms)$ by:
\begin{gather}
((\alpha, \beta) f)(x) = \beta f(\alpha^{-1} x)
\qquad(x \in \SetLegs)
.
\end{gather}
This action corresponds to the relabeling of legs of nodes
by $\alpha$ and the relabeling of terminal points of edges
by $\beta$ of labeled Feynman graph $f$.
This relabeling transforms $f$ to another representation of
the ``same'' Feynman graph.
Two labeled Feynman graphs $f_1$, $f_2$ 
are called \DefTermE{equivalent}
if and only if
there exists $(\alpha, \beta) \in \Gamma$
such that $f_2 = (\alpha, \beta) f_1$ 
($\Gamma$-equivalence relation).
Since an equivalence class is independent of relabeling,
we regard this equivalence class as a \DefTermE{unlabeled Feynman graph}.
We denote the set of all unlabeled Feynman graphs by 
$\SetFeynmanGraphs(\Classes)$:
\begin{gather}
\SetFeynmanGraphs(\Classes)
:= \Bij(\SetLegs, \SetTerms)/(\Gamma_N \times \Gamma_E)
.
\end{gather}
We usually pick up a representative from each equivalence class
under some condition
and consider the representative as an unlabeled graph,
which is more concrete and easier to handle than the equivalence
class.

R.C.~Read \cite{Read1958} proved introducing
the notion of superposition of graphs, 
that the number of unlabeled graphs with fixed degrees of nodes
is calculated by the formula:
\begin{align} \label{eq:fcountvar}
\Abs{\SetFeynmanGraphs(\Space{C})} & 
= Z(\Gamma_N, \SetLegs; s) \Capop_s Z(\Gamma_E, \SetTerms; s)
.
\end{align}
$Z(\Gamma_N, \SetLegs; s)$ and $Z(\Gamma_E, \SetTerms; s)$, 
called \DefTermE{cycle indices},
are polynomials of variable sequence
$s =(s_1, s_2, ...)$, defined by
Eq. (\ref{def:cycleindex})
for the permutation groups $\Gamma_N$ and $\Gamma_E$.
Both groups are direct sums of wreath products of symmetric groups
as shown in 
Eqs. (\ref{def:gammae}) and (\ref{def:gammaed}).
The cycle index 
of a symmetric group is given by Eq. (\ref{eq:zsn}),
that of the wreath product of two groups is calculated
by Eq. (\ref{eq:zreath}), 
that of direct sums of groups is calculated by
Eq. (\ref{eq:zprod}).
Thus we obtain
$Z(\Gamma_N, \SetLegs; s)$ and $Z(\Gamma_E, \SetTerms; s)$.

Operator $\Capop_s$ among polynomials, 
denoted ``$\Omega$'' in ref.\cite{Redfield1927}
and ``$\cap$'' in ref.\cite{HR1973},
is defined by (\ref{eq:capop}).
Formula (\ref{eq:fcountvar}) is proved by Theorem 
\ref{th:bijpargroup} without using method of 
superposition of graphs.

As the result, the number of unlabeled topology graphs is
calculated by polynomial operations determined by
the permutation groups $\Gamma_N$ and $\Gamma_E$ acting on
$\SetLegs$ and $\SetTerms$.
Although the calculation is complicated for hand manipulation, 
it is not so hard to make a computer program.

\NEWPAGE

\section{Generalization for General physics models} 
\label{sect:generalmodel}

In this section we generalize the method described 
in the previous section for the application to
general physics models, where Feynman graphs have 
the following features:
\begin{enumerate}
\item 
There are several particles, which require selective connection
in graphs
among legs of nodes and terminal points of edges constrained
by their particle kinds.

\item 
There are interactions among different kinds of particles.

\item 
A particle flows on an edge.
When a particle is not neutral,
the particle and its anti-particle appear at two terminal points
of an edge, and they cannot be exchanged.

\end{enumerate}
Let $P$ be the set of all particles and anti-particles in the model.
On each leg of a node or
on each terminal point of an edge, an element $p$ of $P$ is attributed.
In this sense a Feynman graph is a kind of colored graph that
legs of nodes are colored by the elements of $P$.

Let $\Degree_p(n)$ be the number of legs of node $n$ 
of incoming particle or anti-particle
$p \in P$.
We require now additional condition to the classification $\Classes$
of nodes that if $n_1, n_2$ in a class $C \in \Classes$, then
$\Degree_p(n_1) = \Degree_p(n_2)$ for all $p$.
We denote the set of legs of nodes of $p$ by $\SetLegs_p$ and
the set of terminal points of edge of $p$ by $\SetTerms_p$.
The numbers of them must be the same: $\Abs{\SetLegs_p} = \Abs{\SetTerms_p}$.
Each element of $\SetLegs_p$ is bound to an element of $\SetTerms_p$.
This means there is a bijection from $\SetLegs_p$ to $\SetTerms_p$.
A labeled Feynman graph is a set of these bijections.
Thus we define $\SetFeynmanGraphs_L(\Classes)$
instead of (\ref{eq:topsetfgl}) by:
\begin{align} \label{eq:setfgl}
\SetFeynmanGraphs_L(\Classes) =
\prod_{p \in P} \Bij(\Space{L}_p, \Space{T}_p)
.
\end{align}
Unlabeled Feynman graphs are obtained
when the symmetry group is defined on 
$\SetFeynmanGraphs_L(\Classes)$.
The number of unlabeled Feynman graphs will be counted with
a similar formula as (\ref{eq:fcountvar}).
Comparing with this formula, 
we take independent
sequence of variables $s^{(p)}$ for each 
$\Bij(\Space{L}_p, \Space{T}_p)$,
and then the operation $\Capop_{s^{(p)}}$ is applied repeatedly 
for all particles $p$.

For the consideration of the symmetry group,
we take an example model with
two neutral scalar particle $\phi_1$ and $\phi_2$ with
interaction:
\begin{gather}
\frac{\lambda}{2!\,2!} \phi_1^2 \phi_2^2
.
\end{gather}
When there are $n_v$ vertices in the node set $\SetNodes$,
there are $2 n_v$ legs for $\phi_1$ and $\phi_2$ each.
The legs of a vertex are numbered 1, 2 for $\phi_1$ and 3, 4 for $\phi_2$.
The local symmetry of a vertex consists 
of $G_1 := \Sym(\Set{1, 2})$ for $\phi_1$
and $G_2 := \Sym(\Set{3, 4})$ for $\phi_2$.
The group $G_1$ acts on $\SetLegs_1$ and $G_2$ on $\SetLegs_2$.
When $n_{x i}$ is the number of external particles of $\phi_i$,
the permutation group $(\Gamma_N, \SetLegs)$ becomes
\begin{gather}
\Gamma_N 
= S_1[S_1]^{n_{x 1}} \times  S_1[S_1]^{n_{x 2}} \times S_{n_v}[G_1 \times G_2]
,\\
\SetLegs = 
\SetLegs_1 + \SetLegs_2
.
\end{gather}
It is noted that the part
of $\Gamma_N$ acts on $\SetLegs_i$ is
$S_1[S_1]^{n_{x i}} \times S_{n_v}[G_i]$, where $S_{n_v}$ appears in
common.
Group $\Gamma_N$ keeps $\SetLegs_i$ invariant separately for $i=1,2$:
$\Gamma_N \SetLegs_i \subset \SetLegs_i$.
For each $\gamma \in \Gamma_N$ we define 
$\gamma_i := \gamma | \SetLegs_i$, 
the limitation of the domain of $\gamma$ to $\SetLegs_i$.
We allocate variable sequence $s = (s_1, s_2, ...)$ for $\SetLegs_1$, 
and $t = (t_1, t_2, ...)$ for $\SetLegs_2$.
We define our extended cycle index as:
\begin{gather}
Z(\Gamma_N, (\SetLegs_1, \SetLegs_2); s, t) 
= \frac{1}{\Abs{\Gamma}} \prod_{\gamma \in \Gamma} 
  \zeta(\gamma_1; s) \, \zeta(\gamma_2; t)
\end{gather}
instead of Eq. (\ref{def:cycleindex}).

Similarly for $\SetTerms$ the permutation group 
$(\Gamma_E, \SetTerms)$ is defined by
\begin{gather}
\Gamma_E 
= \Composition{S_{\Abs{\SetTerms_1}}}{S_2} \times 
  \Composition{S_{\Abs{\SetTerms_2}}}{S_2}
,\\
\SetTerms = 
\SetTerms_1 + \SetTerms_2
.
\end{gather}
The part of the group $\Gamma_E$ acting on $\SetTerms_j$ is
$S_{\Abs{\SetTerms_j}}[S_2]$.

When the model includes charged particles,
both particle and its anti-particle appear
at the terminal points of an edge,
the factor 
$\Composition{S_{\Abs{\SetTerms_p}}}{S_2}$
of $\Gamma_E$,
is replaced by
$\Composition{S_{\Abs{\SetTerms_p}}}{S_1 \times S_1}$.

We prove the following formula in Appendix \ref{sect:cycleindex}
in an extended form,
and then we can calculate the number of unlabeled Feynman graphs:
\begin{align} \label{eq:bjitwosp}
\begin{split}
\Abs{\SetFeynmanGraphs} &
:= 
 \Abs{(\Bij(\SetLegs_1, \SetTerms_1) \times \Bij(\SetLegs_2, \SetTerms_2)) /
 (\Gamma_N \times \Gamma_E)} 
\\ & \,
=
 Z(\Gamma_N, (\SetLegs_1, \SetLegs_2); s, t) 
\Capop_s \Capop_t
Z(\Gamma_E, (\SetTerms_1, \SetTerms_2); s, t) 
.
\end{split}
\end{align}

We generalize these ideas in Appendix \ref{sect:cycleindex}
for the general cases.
We introduce notions of \DefTermE{I-partition}
and \DefTermE{I-permutation group} corresponding to 
the node-classification and the invariant permutation group.
Our extended cycle index is defined by Eq. (\ref{def:zppermset}).
The direct sums of two I-permutation groups 
are calculated 
with Theorems \ref{theorem:multggi} and \ref{theorem:multiii},
and wreath product 
with Theorem \ref{theorem:multwreath}.
A generalized form of Eq. (\ref{eq:bjitwosp})
is proved in Theorem \ref{th:multibijpargroup}.

\NEWPAGE

\section{Connected Graphs} \label{sect:connected}

In this section we calculate the number of unlabeled connected Feynman graphs
$F_C(\Classes) := \Abs{\SetFeynmanGraphs_C(\Classes)}$ from 
the table of numbers of unlabeled Feynman graphs
$F(\Classes) := \Abs{\SetFeynmanGraphs(\Classes)}$
for various classifications of nodes $\Classes$.
We write
$\Abs{\Classes} = (\Abs{C_1}, \Abs{C_2}, ..., \Abs{C_r})
 \in \SetInteger_{\geq 0}^r$ 
for $\Classes =(C_1, C_2, ..., C_r)$.
We fix the maximal possible number $r$ for our practical calculations.

Let $\Classes$ and $\Classes'$ be different two node-classifications.
If $a = \Abs{\Classes} = \Abs{\Classes'}$ then
$F(\Classes) = F(\Classes')$,
since we can obtain $\Classes'$ from $\Classes$ and
$\SetFeynmanGraphs_L(\Classes')$ from
$\SetFeynmanGraphs_L(\Classes)$
by relabeling nodes,
and there is a one-to-one correspondence between
$\SetFeynmanGraphs(\Classes)$ and
$\SetFeynmanGraphs(\Classes')$.
Thus the notation $F(a) := F(\Classes)$
is well-defined
and $F_C(a) := F_C(\Classes)$ is as well.

For an $r$-array of non-negative integers
$a \in \SetInteger_{\geq 0}^r$, 
we consider decomposition of $a$ into a sum of several arrays
in $\SetInteger_{\geq 0}^r$.
We define the following two sets.
\begin{align} \label{def:maintv}
M(a) &
:= \BigSetIn{b \in \SetInteger^r_{\geq 0}}{b_j \leq a_j\;(\Forall j)}
,\\ \label{def:laintv}
L(a) &
:= \BigSetIn{\sigma : M(a)\rightarrow \SetInteger_{\geq 0}}{
            a_j = \sum_{b \in M(a)} \sigma(b) \cdot b_j\;(\Forall j)}
.
\end{align}
Set $M(a)$ consists of all possible $r$-arrays which may appear in
the decomposition of $a$,
and $\sigma \in L(a)$ represents a decomposition of $a$
such that $b \in M(a)$ appears $\sigma(b)$ times.

It it easy to see that
for each $\sigma \in L(a)$\;($a = \Abs{\Classes}$) there is a partition 
$\Set{\Space{D}_j}$ of $\Classes$\;(i.e. $\sum_j \Space{D}_j = \Classes$) 
such that
\begin{gather} \label{eq:tildespacedb}
\sigma(b) = \Abs{\tilde{\Space{D}}_b}
,\qquad
\tilde{\Space{D}}_b := \SetIn{\Space{D}_j}{\Abs{\Space{D}_j} = b}
\qquad (b \in L(a))
.
\end{gather}
Let us take a labeled connected graph
$B_j \in \SetFeynmanGraphs_{LC}(\Space{D}_j)$ for all $j$ then
we get a labeled Feynman graph
by considering $\Set{B_j}$ its all connected components.
In this way we obtain graphs of $\SetFeynmanGraphs_{L}(\Classes)$
in the sequence:
\begin{gather*}
\sigma 
\longrightarrow \Set{\Space{D}_j} 
\longrightarrow \prod_j \SetFeynmanGraphs_{LC}(\Space{D}_j)
\subset \SetFeynmanGraphs_{L}(\Classes)
.
\end{gather*}
Repeating this procedure for all $\sigma \in L(a)$, we obtain
all the elements of $\SetFeynmanGraphs_{L}(\Classes)$.
For counting unlabeled graphs, we must eliminate equivalent graphs.
If $\Abs{\Space{D}_i} \neq \Abs{\Space{D}_j}$ then $\Space{D}_i$ is not
equivalent to $\Space{D}_j$ and 
there are no-equivalent graphs between
$\SetFeynmanGraphs_{LC}(\Space{D}_i)$ 
and
$\SetFeynmanGraphs_{LC}(\Space{D}_j)$.
Thus duplication of graphs may appear only when 
$\sigma(b) \geq 2$ for some $b$ among 
$\SetFeynmanGraphs_{LC}(\Space{D}_j)$ with different $j$.
If array $a$ satisfies $a_j \leq 1\;(\Forall j)$,
then $\Abs{\tilde{\Space{D}}_b} \leq 1\;(\Forall b)$
and $\SetFeynmanGraphs_{L}(\Classes)$ includes no duplicated graphs
except for inside of each
$\SetFeynmanGraphs_{LC}(\Space{D}_j)$,
which are deleted in
$\SetFeynmanGraphs_{C}(\Space{D}_j)$.
Thus we obtain for this case:
\begin{gather}
F(a) = \sum_{\sigma \in L(a)} \prod_{b \in M(a)} F_C(b)^{\sigma(b)}
\quad (\sigma(b) = 0, 1)
.
\end{gather}
For the general cases, we have the following theorem.

\begin{Theorem} \label{theorem:allfromconnected}
For $a \in \SetInteger_{\geq 0}^r$, 
\begin{gather} \label{eq:allfromconnected}
F(a) = \sum_{\sigma \in L(a)} \prod_{b \in M(a)} 
       \Binom{F_C(b) + \sigma(b) - 1}{\sigma(b)} 
.
\end{gather}
\end{Theorem}

\begin{proof}
Let us fix $\sigma \in L(a)$ and the corresponding partition
$\Set{\Space{D}_j}$ of $\Classes$.
As we have discussed before, equivalent connected components may 
appear only when $\sigma(b) \geq 2$.
For all $\Space{D}_i, \Space{D}_j \in \tilde{\Space{D}}_b$,
$\SetFeynmanGraphs_C(\Space{D}_i)$ and $\SetFeynmanGraphs_C(\Space{D}_j)$
are $\Gamma(\Classes)$-equivalent.
The number of inequivalent configurations of 
selecting one from each $\SetFeynmanGraphs_C(\Space{D}_i)$ 
is equal to the number of combinations of 
selecting $\sigma(b)$ elements with duplication
from the set of $F_C(b)$ elements.
Thus we obtain
\begin{gather*}
N_b = \Binom{F_C(B) + \sigma(b) - 1}{\sigma(b)}
.
\end{gather*}
By repeating this counting we obtain 
Eq. (\ref{eq:allfromconnected}).
\end{proof}
This proof is not rigorous because it is not clear how 
these discussions are logically related to the definitions 
of labeled and unlabeled graphs.
We show a more rigorous proof 
in Appendix \ref{sect:conproof}.

As array $a$ itself is one of elements of $M(a)$,
$\sigma_a$ defined by
$\sigma_a(b) := \delta(a = b)$ is an element of $L(a)$.
With $L'(a) := L(a) \setminus \Set{\sigma_a}$,
we can rewrite Eq. (\ref{eq:allfromconnected}) to
\begin{gather} \label{eq:fceqfcfc}
F_C(a) = F(a) - \sum_{\sigma \in L'(a)} \prod_{b \in M(a)} 
       \Binom{F_C(b) + \sigma(b) - 1}{\sigma(b)} 
.
\end{gather}
Each element $b \in M(a)$ in the right-hand with $\sigma(b) > 0$
satisfies $\sum_j b_j < \sum_j a_j$.
We can calculate $F_C(a)$ in a recursive way 
in increasing order of $\sum_j a_j$.

As $\sum_j a_j$ increases, the sizes of $M(a)$ and $L(a)$ grow rapidly.
This method can be improved for special cases where 
there is a class $C_k \in \Classes$ with $\Abs{C_k}=1$.
We use a notation for this case:
\begin{gather}
L_k(a) := 
\BigSetIn{(b, c) \in (\SetInteger_{\geq 0}^r)^2}{b_k = 1,\;c = a - b}
.
\end{gather}

\begin{Theorem}
When $a \in \SetInteger_{\geq 0}^r$ has an element $a_k = 1$,
\begin{gather} \label{eq:feqfc1}
F(a) = \sum_{(b, c) \in L_k(a)} F_C(b) \, F(c)
.
\end{gather}
\end{Theorem}
\begin{proof}
From our assumption $a_k=1$, 
$b \in M(a)$ is uniquely determined 
for each $\sigma \in L(a)$ such that $\sigma(b) > 0$ and $b_k = 1$.
We write such $b$ as $b_\sigma$.
It is clear that $\sigma(b_\sigma) = 1$.
From Eq. (\ref{eq:allfromconnected}) we obtain
\begin{gather*}
F(a) = \sum_{\sigma \in L(a)} 
       F_C(b_\sigma) \;
      \prod_{d \in M(a)\setminus\Set{b_\sigma} }
       \Binom{F_C(d) + \sigma(d) - 1}{\sigma(d)} 
\end{gather*}
It is easy to show that 
the correspondence between
$\sigma \in L(a)$ and 
$(b, \rho)$\;($(b, c) \in L_k(a),\;\rho \in L(c)$) under
the conditions $b = b_\sigma$ and $c = a - b_\sigma$
is a bijection.
Thus we obtain
\begin{align*}
F(a) &
= \sum_{(b, c) \in L_k(a)}
       F_C(b) \;
      \prod_{\rho \in L(c)}
      \prod_{d \in M(c)}
       \Binom{F_C(d) + \sigma(d) - 1}{\sigma(d)} 
\\ &
= \sum_{(b, c) \in L_k(a)} F_C(b) \, F(c)
.
\end{align*}
\end{proof}

With $L_k'(a) := L_k(a) \setminus \Set{(a, (0, ..., 0))}$,
we can rewrite Eq.(\ref{eq:feqfc1}) to
\begin{gather} \label{eq:fceqfcf}
F_C(a) = F(a) -
\sum_{(b, c) \in L_k'(a)} F_C(b) \, F(c)
.
\end{gather}
Now we can calculate $F_C(a)$ in a recursive way, as before.

As the result,
we calculate $F_C(a)$ by 
Eq. (\ref{eq:fceqfcf}) when $a$ has an element $a_k=1$,
and by
Eq. (\ref{eq:fceqfcfc}) for other cases.
Since $L_k(a)$ has less elements than $L(a)$, we expect
the calculation becomes faster.

\NEWPAGE

\section{Examples} \label{sect:examples}

We have developed a \texttt{python} program 
for a test implementation of our method.
We have prepared functions of
simple operations of polynomials including 
addition and multiplication.
With these functions
we have implemented
the definition of cycle indices for symmetric groups,
direct sums, wreath product, ``$\Capop$'' operations 
for I-permutation groups, and a function of counting 
the number of unlabeled connected Feynman graphs.

Using the resulting numbers counted by this program, 
we have checked the number of connected
graphs generated by a program written with 
program library \texttt{grcc}
of Feynman graph generation included in
FORM5.0 system\cite{form5}.
We found both results are consistent.

We show the number of unlabeled connected Feynman graphs for 
two physics models described below.

~\par\noindent
\textbf{1. A model with 2 neutral scalars}

\begin{table}[!ht]
\captionsetup{width=.9\linewidth,font=footnotesize} 
{\footnotesize
\begin{align*}
 & 
\begin{array}{|r|r|r|r|r|}
\hline
N_{\text{loop}} & (N_1, N_2) & & &  \\
                & =(0, 0) & (2, 0) & (2, 2) & (4, 0) \\
\hline
 0 & ~~~~~~~~~~ & ~~~~~~~~~~ & ~~~~~~~~~1 & ~~~~~~~~~1 \\
 1 & ~~~~~~~~~~ & ~~~~~~~~~2 & ~~~~~~~~12 & ~~~~~~~~14 \\
 2 & ~~~~~~~~~3 & ~~~~~~~~10 & ~~~~~~~132 & ~~~~~~~154 \\
 3 & ~~~~~~~~~9 & ~~~~~~~~61 & ~~~~~1~468 & ~~~~~1~700 \\
 4 & ~~~~~~~~31 & ~~~~~~~433 & ~~~~17~005 & ~~~~19~389 \\
 5 & ~~~~~~~138 & ~~~~~3~513 & ~~~208~342 & ~~~233~340 \\
 6 & ~~~~~~~734 & ~~~~31~974 & ~2~719~394 & ~2~990~770 \\
 7 & ~~~~~4~842 & ~~~325~152 & ~~~~~~~~~~ & ~~~~~~~~~~ \\
 8 & ~~~~36~973 & ~~~~~~~~~~ & ~~~~~~~~~~ & ~~~~~~~~~~ \\
\hline
\end{array}
\\
 & 
\begin{array}{|r|r|r|r|r|}
\hline
N_{\text{loop}} & (4, 2) & (6, 0) \\
\hline
 0 & ~~~~~~~~10 & ~~~~~~~~10 \\
 1 & ~~~~~~~258 & ~~~~~~~290 \\
 2 & ~~~~~4~830 & ~~~~~5~590 \\
 3 & ~~~~81~884 & ~~~~94~980 \\
 4 & ~1~352~624 & ~1~554~000 \\
 5 & 22~542~970 & 25~516~410 \\
\hline
\end{array}
\end{align*}
\caption[
The numbers of unlabeled connected Feynman graphs in model ``\texttt{phi2p4}''.]%
{
The numbers of unlabeled connected Feynman graphs in model ``\texttt{phi2p4}''
for physical processes
with external $(N_1, N_2)$ particles for ($\phi_1$, $\phi_2$)
and with $N_{\text{loop}} := N_e - N_n + 1$ loops.
All counted numbers are compared with the result of \texttt{grcc}
and agreed.
}
\label{table:phi2p4}
}
\end{table}

We define physics model ``\texttt{phi2p4}'' 
consists of two neutral scalar particles 
$\phi_1$ and $\phi_2$
with three interactions 
$\phi_1^4$, $\phi_2^4$ and $\phi_1^2 \phi_2^2$.
The numbers of unlabeled connected Feynman graphs in several process with
several loops are shown in table \ref{table:phi2p4}.

~\par\noindent
\textbf{2. QCD with one quark}

\begin{table}[!ht]
\captionsetup{width=.9\linewidth,font=footnotesize} 
{\footnotesize
\begin{align*}
 & 
\begin{array}{|r|rc|rc|rc|}
\hline
N_{\text{loop}} & \multicolumn{2}{c|}{(N_g, N_q)=(0, 0)} 
   & (1, 0) & & (0, 1) & \\
\hline
 0 & ~~~~~~~~~~~~~ &   & ~~~~~~~~~~~~~ &   & ~~~~~~~~~~~~~ &    \\
 1 & ~~~~~~~~~~~~~ &   & ~~~~~~~~~~~~3 & * & ~~~~~~~~~~~~4 & *  \\
 2 & ~~~~~~~~~~~10 & * & ~~~~~~~~~~~25 & * & ~~~~~~~~~~~54 & *  \\
 3 & ~~~~~~~~~~~74 & * & ~~~~~~~~~~345 & * & ~~~~~~~~1~001 & *  \\
 4 & ~~~~~~~~~~787 & * & ~~~~~~~~6~361 & * & ~~~~~~~22~541 & *  \\
 5 & ~~~~~~~12~034 & * & ~~~~~~142~351 & * & ~~~~~~587~288 & *  \\
 6 & ~~~~~~238~729 & * & ~~~~3~696~404 &   & ~~~17~247~406 &    \\
 7 & ~~~~5~688~891 &   & ~~108~308~667 &   & ~~561~591~691 &    \\
\hline
\end{array}
\\
 & 
\begin{array}{|r|rc|rc|rc|}
\hline
N_{\text{loop}} & (2, 0) & & (1, 1) & & (3, 0) & \\
\hline
 0 & ~~~~~~~~~~~~1 &   & ~~~~~~~~~~~~1 & * & ~~~~~~~~~~~~1 & *  \\
 1 & ~~~~~~~~~~~~7 & * & ~~~~~~~~~~~17 & * & ~~~~~~~~~~~32 & *  \\
 2 & ~~~~~~~~~~127 & * & ~~~~~~~~~~394 & * & ~~~~~~~~~~968 & *  \\
 3 & ~~~~~~~~2~829 & * & ~~~~~~~10~447 & * & ~~~~~~~30~745 & *  \\
 4 & ~~~~~~~73~125 & * & ~~~~~~308~215 & * & ~~~~1~034~978 & *  \\
 5 & ~~~~2~117~634 & * & ~~~~9~967~370 & * & ~~~37~031~624 & *  \\
 6 & ~~~67~562~666 &   & ~~350~242~030 &   & 1~408~683~189 &    \\
 7 & 2~349~761~068 &   & ~~~~~~~~~~~~~ &   & ~~~~~~~~~~~~~ &    \\
\hline
\end{array}
\\
 & 
\begin{array}{|r|rc|rc|rc|}
\hline
N_{\text{loop}} & (0, 2) & & (2, 1) & & (4, 0) & \\
\hline
 0 & ~~~~~~~~~~~~2 & * & ~~~~~~~~~~~~3 & * & ~~~~~~~~~~~~4 & *  \\
 1 & ~~~~~~~~~~~58 & * & ~~~~~~~~~~109 & * & ~~~~~~~~~~223 & *  \\
 2 & ~~~~~~~~1~740 & * & ~~~~~~~~3~779 & * & ~~~~~~~~9~842 & *  \\
 3 & ~~~~~~~55~364 & * & ~~~~~~133~951 & * & ~~~~~~412~265 & *  \\
 4 & ~~~~1~883~184 & * & ~~~~4~960~030 & * & ~~~17~280~765 & *  \\
 5 & ~~~68~553~462 &   & ~~193~372~815 &   & ~~741~325~494 &    \\
\hline
\end{array}
\end{align*}
\caption[
The numbers of unlabeled connected Feynman graphs in model ``\texttt{qcd1}''.]%
{
The numbers of unlabeled connected Feynman graphs in model ``\texttt{qcd1}'' of
physical processes
with external $(N_g, N_q)$ particles 
($N_g$ gluons and $N_q$ $q$-$\overline{q}$ pairs)
and with $N_{\text{loop}}$ loops.
Mark ``$*$'' indicates that it is compared with the result of
``\texttt{grcc}''.
All of comparisons agreed.
}
\label{table:qcd1}
}
\end{table}

We define physics model ``\texttt{qcd1}'' of QCD with one quark.
It consists of particles :
gluon $g$, Faddeev-Popov-ghost $\chi, \chi^*$ 
and one quark $q$, $\overline{q}$, and
interactions : 
$g g g$, $g g g g$, $g \overline{q} q$ and $g \chi \chi^*$.

The numbers of unlabeled connected Feynman graphs in several process with
several loops are shown in table \ref{table:qcd1}.

~\par

The number of Feynman graphs 
increases rapidly as the number of nodes increases 
and also as the numbers of particles and interactions 
in the physics model increase.
This reflects the fact that
the size and the complexity of polynomials appearing in the calculation
increase rapidly for these situations.
These properties will require more memory and CPU-time for big problems.

\NEWPAGE

\section{Conclusion}

A combinatorial method is developed for counting
unweighted number
of all Feynman graphs
for any physical process
under any physics model.
This method generalizes available combinatorial method 
 \cite{Read1958, HR1973}
limited to ``topology graphs''.
An algorithm of counting the number of connected Feynman graphs
is also developed.

These methods are useful for checking Feynman graph
generators, 
especially for physical processes with a big number of 
Feynman graphs.
Combining with counting method of number of Feynman graphs
weighted by the symmetry factors
\cite{cvitanovic1978, kaneko2018}, one will obtain more strict
tests, since numerical calculations of Feynman amplitudes require
both the set of Feynman graphs and their symmetry factors.

We have implemented our methods in
a \texttt{python} program and have shown some
numbers of connected graphs in two physics models;
one with two neutral scalar particles 
interacting through a mixing interaction,
and the other for QCD with one quark.

These methods are of course applicable to QED.
However, Furry's theorem usually used in this model is 
not included in our method.

In the counting of weighted Feynman graphs, one can calculate also
the number of \DefTermE{one-particle irreducible} 
(or \DefTermE{two-edge-connected}) Feynman graphs.
It is desirable to make possible to count unweighted number of
them.

\section*{Acknowledgment}
The author thanks members of KEK computing research center 
for the support of his work.
\NEWPAGE
\appendix
\renewcommand{\theequation}{\Alph{section}.\arabic{equation}}

\section{Cycle index and its generalization} \label{sect:cycleindex}

In this section we prove some theorems necessary for
counting Feynman graphs.
At first we introduce tools used for counting topology graphs,
and then extend them for Feynman graphs in general physics models.

\subsection{Cycle index}

Let $X$ be a finite set and $\Sym(X)$, 
the \DefTermE{symmetric group of $X$}, 
be the set of all permutations
of elements of $X$ ($\Abs{\Sym(X)}=\Abs{X}!$).
A group $\Gamma$ is called \DefTermE{permutation group} when it
is a subgroup of $\Sym(X)$.
Here, the action of elements of $\Gamma$ on elements of 
$X$ is defined, and the set $X$ is called \DefTermE{$\Gamma$-space}.
The following discussions largely depend on not only on the abstract
structure of $\Gamma$ but also on the $\Gamma$-space $X$, 
and we sometimes denote the
permutation group by $(\Gamma, X)$.
The number of elements $\Abs{X}$ of $X$ is called the \DefTermE{degree}
of $(\Gamma, X)$.
For $J_n := \Set{1, 2, ..., n}$ we write $S_n := (\Sym(J_n), J_n)$,
the \DefTermE{symmetric group of degree $n$}.

We consider a polynomial $Z(\Gamma, X; s)$, called 
\DefTermE{Group-Reduction Function} \cite{Redfield1927} or
\DefTermE{cycle index} \cite{Polya1937},
defined for a permutation group $(\Gamma, X)$
with respect to a sequence of variables
$s = (s_1, s_2, ...)$ of finite length.
Before introducing cycle index, we define some symbols.
A permutation $\gamma \in (\Gamma, X)$ is uniquely decomposed in a
product of commuting \DefTermE{cycles} (cyclic permutations): 
$\gamma = c_1 c_2 \cdots c_p$.%
\footnote{See, for example, \cite[Theorem 5.1.1]{hall1959}}
The set of all these cycles of $\gamma$ are denoted by 
$\Cycle(\gamma; \Gamma, X)$ or simply $\Cycle(\gamma)$.
We sometimes regard a cycle $c \in \Cycle(\gamma)$ 
as a subset of $X$,
and then $\Cycle(\gamma)$ becomes a \DefTermE{partition} of $X$\;
(i.e. $X = \sum_{c \in \Cycle(\gamma)} c$).

Let $R = \SetRational[s] = \SetRational[s_1, s_2, ...]$ be the
polynomial ring over rational numbers.
Cycle index of $(\Gamma, X)$ is defined as a polynomial by
\begin{gather} \label{def:cycleindex}
Z(\Gamma, X; s) 
:= \frac{1}{\Abs{\Gamma}}\; \sum_{\gamma \in \Gamma} \zeta(\gamma; s)
,\\ \label{eq:zetagamma}
\zeta(\gamma; s) := \prod_{c \in \Cycle(\gamma)} s_{\Abs{c}}
.
\end{gather}
For example, for $X = J_4$ and 
\begin{gather*}
\Gamma = \Set{(1) (2) (3) (4),\; (1\;2) (3) (4),\; (1) (2) (3\;4),\;
               (1\;2) (3\;4)}
,
\end{gather*}
we have
\begin{gather*}
Z(\Gamma, X; s) = \frac{s_1^4 + 2 s_2 s_1^2 + s_2^2}{4}
.
\end{gather*}
We rewrite this expression.
Let $n$ be a positive integer and let
\begin{gather}
\PartN_n := 
\BigSetIn{\alpha \in \SetInteger_{\geq 0}^n }{
              \sum_{j=1}^n j \,\alpha_j = n}
\end{gather}
be the set of all partitions of $n$.
We also define $\nu : \Gamma \rightarrow \PartN_n$ by
\begin{gather}
\nu(\gamma)_j := \BigAbs{\BigSetIn{c \in \Cycle(\gamma)}{\Abs{c}=j} }
\end{gather}
and is called \DefTermE{cycle partition}.
Cycle index is rewritten as:
\begin{align} \label{eq:zgxln}
Z(\Gamma, X; s) &
= \frac{1}{\Abs{\Gamma}}\; \sum_{\sigma \in \PartN_{\Abs{X}}} 
  N(\Gamma, X; \sigma) \, \zeta(\sigma; s)
,\\ \label{def:zgxs}
N(\Gamma, X; \sigma) &
:= 
\Abs{ \SetIn{\gamma \in (\Gamma, X)}{\nu(\gamma) = \sigma} }
,\\ \label{def:zetasigma}
\zeta(\sigma; s) &
:= \prod_{j} s_{j}^{\sigma_j}
\qquad(\sigma \in \PartN_n)
.
\end{align}
$N(\Gamma, X; \sigma)$ is
the number of permutations in group $(\Gamma, X)$
whose cycle partitions equal to $\sigma$.
Mapping $\zeta$ defined by Eq. (\ref{eq:zetagamma})
is expressed by $\zeta(\gamma; s) = \zeta(\nu(\gamma); s)$.

\ITEMT{Symmetric group} :
We express $Z(S_n; s)$ in an explicit form.
Before showing it, we remember
some notations in group theory.
Let $\Stab_\Gamma(x)$ for $x \in X$ be the \DefTermE{stabilizer},
a subgroup of $\Gamma$ defined by:
\begin{gather}
\Stab_\Gamma(x) = \SetIn{\gamma \in \Gamma}{\gamma x = x}
.
\end{gather}
It satisfies relation
$\Stab_\Gamma(\gamma x) = \gamma \Stab_\Gamma(x) \gamma^{-1}$.
An \DefTermE{orbit} of $\Gamma$ including $x$ is represented by 
$\Gamma\,x = \SetIn{\gamma \, x}{\gamma \in \Gamma}$ 
and we obtain the
following theorem from an elementary group theory.%
\footnote{See, for example, \cite[1.4.1(i)]{robinson1996}}
\begin{Theorem}
In permutation group $(\Gamma, X)$
\begin{gather} \label{eq:orbitstab}
\Abs{\Gamma} = \Abs{\Gamma \, x} \Abs{\Stab_{\Gamma}(x)}
\quad(\Forall x \in X)
.
\end{gather}
\end{Theorem}

\begin{proof}
Let $\Delta := \Stab_{\Gamma}(x)$ and decompose $\Gamma$ by
the cosets of $\Delta$:
\begin{gather*}
\Gamma = t_1 \Delta + t_2 \Delta + \cdots + t_k \Delta
,\quad
k = \frac{\Abs{\Gamma}}{\Abs{\Delta}}
.
\end{gather*}
Then $\Gamma x = \SetIn{t_i x}{i = 1, ..., k}$.
If $t_i x = t_j x$ then $t_j^{-1} t_i \in \Delta$
and $i=j$.
This means $\Abs{\Gamma x}= k$.
\end{proof}
A group is considered as a permutation group acting on itself by
the \DefTermE{inner automorphism} : $I_\rho : \Gamma \rightarrow \Gamma$;
$\gamma \mapsto \rho \gamma \rho^{-1}$ corresponding to $\rho \in \Gamma$.
For a cycle we have
\begin{gather} \label{eq:irhocucle}
I_\rho (x_1, x_2, ..., x_l) = (\rho x_1, \rho x_2, ..., \rho x_l)
.
\end{gather}
This permutation group is denoted by $(\Inn \Gamma, \Gamma)$
with $\Inn \Gamma = \SetIn{I_\rho}{\rho \in \Gamma}$.
Applying 
Eq. (\ref{eq:orbitstab})
to this permutation group,
we obtain 
\begin{gather}
n! = \Abs{(\Inn S_n)  \gamma} \, \Abs{\Stab_{\Inn S_n}(\gamma)}
.
\end{gather}
By an elementary combinatorial calculation
we obtain:
\begin{gather} \label{eq:stabsn}
\Abs{\Stab_{\Inn S_n}(\gamma)} 
= \eta(\nu(\gamma))
,\\
\label{eq:zetaeta}
\eta(\sigma)
:= \prod_{k=1}^{n} \sigma_k!\, k^{\sigma_k}
\qquad(\sigma \in \PartN_n)
.
\end{gather}

\begin{Theorem}
The following relation holds:
\begin{gather} \label{eq:zsnpartn}
Z(S_n; s) 
= \sum_{\sigma \in \PartN_n} \frac{\zeta(\sigma; s)}{\eta(\sigma)}
.
\end{gather}
\end{Theorem}

\begin{proof}
It is easy to show, using Eq. (\ref{eq:irhocucle}), that
for $\gamma_1, \gamma_2 \in S_n$ the condition 
$\nu(\gamma_1) = \nu(\gamma_2)$ is equivalent to
$\gamma_2 \in (\Inn S_n) \gamma_1$.%
\footnote{See, for example, \cite[Theorem 5.1.3]{hall1959}}
We obtain for $N$ function defined by Eq. (\ref{def:zgxs}):
\begin{gather}
N(S_n; \nu(\gamma)) 
= \Abs{(\Inn S_n ) \gamma}
= \frac{n!}{\Abs{\Stab_{\Inn S_n}(\gamma)}}
.
\end{gather}
Combining Eq. (\ref{eq:zgxln}) with (\ref{eq:stabsn}),
we obtained the theorem.
\end{proof}

Cycle index $Z(S_n; s)$ can also be calculated
by the following recursive relation:
\begin{gather} \label{eq:zsn}
Z(S_n; s) = \frac{1}{n} \sum_{k=1}^n s_k \, Z(S_{n-k}; s)
,\quad
Z(S_0; s) = 1
,\quad
Z(S_1; s) = s_1
,
\end{gather}
where $S_1 = 1$ is the group consists of only the identity permutation
and $S_0 = \emptyset$ is introduced for a notational convenience.
One will derive this formula by fixing an element $x$ of $X$
and classifying permutations by the length of their cycles 
which includes $x$.
With this formula it is easy to write a computer program of 
generating $Z(S_n; s)$.

\ITEMT{Direct sum} :
Let $(\Gamma_X, X)$ and $(\Gamma_Y, Y)$ be two permutation groups,
$X + Y$ be the direct sum of $X$ and $Y$.
We define an action of an element of 
$(\alpha, \beta) \in \Gamma_X \times \Gamma_Y$ on $X+Y$ by
\begin{gather}
(\alpha, \beta) z =
\begin{cases}
\alpha z & (z \in X)
,\\
\beta z & (z \in Y)
.
\end{cases}
\end{gather}
We call this permutation group the \DefTermE{direct sum} 
of two permutation groups and denote
by $(\Gamma_X \times \Gamma_Y, X + Y)$.
It is noted that this permutation group is different from 
the \DefTermE{direct product}
$(\Gamma_X \times \Gamma_Y, X \times Y)$
of two permutation groups.

It is easy to see the following relations
for any $(\alpha, \beta) \in (\Gamma_X \times \Gamma_Y, X + Y)$:
\begin{align} 
\Cycle((\alpha, \beta)) &
= \Cycle(\alpha) + \Cycle(\beta)
,\\ \label{eq:zetaprod}
\zeta((\alpha, \beta); s) &
= \zeta(\alpha; s) \, \zeta(\beta; s)
.
\end{align}

\begin{Theorem}
For two permutation groups
$(\Gamma_X, X)$ and $(\Gamma_Y, Y)$,
\begin{gather} \label{eq:zprod}
Z(\Gamma_X \times \Gamma_Y, X + Y; s) 
= Z(\Gamma_X, X; s) \, Z(\Gamma_Y, Y; s)
.
\end{gather}
The right-hand side is the product of two polynomials.
\end{Theorem}

\begin{proof}
From Eq. (\ref{eq:zetaprod}), we obtain
\begin{align*}
Z(\Gamma_X \times \Gamma_Y, X + Y; s) &
= \frac{1}{\Abs{\Gamma_X \times \Gamma_Y}}
  \sum_{(\alpha, \beta) \in \Gamma_X \times \Gamma_Y}
  \zeta((\alpha, \beta); s)
\\ &
= \frac{1}{\Abs{\Gamma_X}}
  \frac{1}{\Abs{\Gamma_Y}}
  \sum_{\alpha \in \Gamma_X}
  \sum_{\beta \in \Gamma_Y}
  \zeta(\alpha; s) \, \zeta(\beta; s)
\\ &
= Z(\Gamma_X, X; s) \, Z(\Gamma_Y, Y; s)
.
\end{align*}
\end{proof}

\ITEMT{Wreath product}%
\footnote{
\cite[\S 5.9]{hall1959}, 
\cite[p.35]{robinson1996} } :
Let $(\Gamma_X, X)$ and $(\Gamma_Y, Y)$ be two permutation groups,
and $\Map(X, \Gamma_Y)$ be the set of all mapping from $X$ to $\Gamma_Y$.
The \DefTermE{wreath product}
$(\Gamma_Y \wr \Gamma_X,\, X \times Y)$ or 
the \DefTermE{composition}
$(\Composition{\Gamma_X}{\Gamma_Y},\, X \times Y)$
is defined by 
\begin{gather}
\Composition{\Gamma_X}{\Gamma_Y}
:= \Gamma_X \times \Map(X, \Gamma_Y)
\end{gather}
with action of
$(\rho, \sigma) \in \Composition{\Gamma_X}{\Gamma_Y}$
defined on 
$(x, y) \in X \times Y$ by:
\begin{gather} \label{def:wreathoper}
(\rho, \sigma) (x, y) = (\rho x, \sigma(x) y) \in X \times Y
.
\end{gather}
Let us imagine that each object $x \in X$ has an internal space
$Y$ with local symmetry $(\Gamma_Y, Y)$.
A global permutation of $X$ is defined by $\rho \in \Gamma_X$
and a local permutation of $Y$ inside $x$ is defined by 
$\sigma(x) \in \Gamma_Y$.
The wreath product combines these two kinds of permutations.
We are going to show that its cycle index
is calculated by Theorem \ref{theorem:zwreath}.

Let $\rho \in (\Gamma_X, X)$, $d \in \Cycle(\rho)$ and
$\Generate{\rho} = \SetIn{\rho^k}{k \in \SetInteger}$
be the subgroup of $\Gamma_X$ generated by $\rho$.
In considering $d$ as a subset of $X$
we obtain a permutation group
$(\Generate{\rho}, d)$,
since $\Generate{\rho} d \subset d$.
From 
$(\Composition{\Gamma_X}{\Gamma_Y},\, X \times Y)$,
we make the following wreath product
\begin{gather}
(\Composition{\Generate{\rho}}{\Gamma_Y}, d \times Y)
= \SetIn{ (\rho^k, \sigma|d)}{k \in \SetInteger, \;
                              \sigma \in \Map(X, \Gamma_Y)}
,
\end{gather}
where $\sigma|d$ represents a parmutation on $d$ obtained
by limiting the domain of $\sigma$ from $X$ to $d$.
We obtain the following relation by dividing $X$
into its partition $\Cycle(\rho)$:
\begin{gather} \label{eq:cycledivide}
\Cycle((\rho, \sigma); \Composition{\Gamma_X}{\Gamma_Y}, X \times Y)
= \sum_{d \in \Cycle(\rho)} \Space{C}(\rho, \sigma, d)
,\\
\Space{C}(\rho, \sigma, d)
:= \Cycle\Bigl((\rho, \sigma|d); 
       \Composition{\Generate{\rho}}{\Gamma_Y}, d \times Y\Bigr)
.
\end{gather}

\begin{Lemma} \label{lemma:wreathcycle}
Let $(\Gamma_X, X)$ and $(\Gamma_Y, Y)$ be two permutation groups.
With fixing 
$(\rho, \sigma) \in (\Composition{\Gamma_X}{\Gamma_Y},\, X \times Y)$,
the following properties hold:
\begin{enumerate}
\item[(i)]
Let $c \in \Cycle(\rho, \sigma)$ and
$\pi_X(c)$ be the projection of $c$ onto the $X$-axis,
then $\pi_X(c) \in \Cycle(\rho)$

\item[(ii)]
For any $\alpha \in \Map(X, \Gamma_Y)$ and for any
$d = (x_0, x_1, ..., x_{l-1}) \in \Cycle(\rho)$,
let
\begin{gather} \label{eq:varphisurj}
\xi := \alpha(x_{l-1}) \alpha(x_{l-2}) \cdots \alpha(x_0)
\in \Gamma_Y
.
\end{gather}
A mapping 
$\varphi : \Map(X, \Gamma_Y) \rightarrow \Map(\Cycle(\rho), \Gamma_Y)$ 
defined by $\varphi(\alpha)(d) := \xi$
is a surjection.

\item[(iii)]
For fixed $d \in \Cycle(\rho)$ and $\xi$ defined in (ii) 
for $\alpha = \sigma$,
there exists a bijection 
$\psi : \Space{C}(\rho, \sigma, d) \rightarrow \Cycle(\xi)$,
such that
$\Abs{c} = \Abs{d}\,\Abs{\psi(c)}$ for all
$c \in \Space{C}(\rho, \sigma, d)$.
\end{enumerate}
\end{Lemma}

\begin{proof}
We make $X$ and $Y$ are totally ordered sets by numbering their elements
and $X \times Y$ is by the lexicographical ordering of pairs.
We represent a cycle in the form that the first element is the minimum 
of the elements in it.
For $c \in \Space{C}(\rho, \sigma, d)$\;($r=\Abs{c}$)
and $(x_0, y_0) = \min(c)$,
$c$ is represented by
$c = ((x_0, y_0), (x_1, y_1), ..., (x_{r-1}, y_{r-1}))$.

(i):
For $(x, y) \in c$ we have
\begin{align*}
(\rho, \sigma) (x, y) &= (\rho x, \sigma(x) y)
,\\
(\rho, \sigma)^2 (x, y) &= (\rho, \sigma) (\rho x, \sigma(x) y) 
  = (\rho^2 x, \sigma(\rho x) \sigma(x) y)
,\\
& ... \quad
.
\end{align*}
We obtain $\pi_X(c) = (x, \rho x, \rho^2 x, ...)$,
which is a cycle of $\rho$.

(ii):
Let us take $\beta \in \Map(\Cycle(\rho), \Gamma_Y)$.
We define $\alpha \in \Map(X, \Gamma_Y)$ 
for any $e \in \Cycle(\rho)$ by:
\begin{gather}
\alpha(x) =
\begin{cases}
\beta(e) & (x = \min(e))
,\\
\Id & (x \neq \min(e))
.
\end{cases}
\end{gather}
Then $\alpha$ satisfies $\varphi(\alpha)(d) = \beta(d)$ for any $d$.
This means that $\varphi(\alpha) = \beta$ and $\varphi$ is a surjection.

(iii):
Let
$l=\Abs{d}$, $x_0 = \min(d)$
and
$c \in \Space{C}(\rho, \sigma, d)$\;($r = |c|$) be represented by
\begin{gather*}
c = ((x_0, y_0), (x_1, y_1), ..., (x_{r-1}, y_{r-1}))
.
\end{gather*}
We define $\xi_j \in \Gamma_Y$ for all $j \in \SetInteger$ by:
\begin{gather}
\xi_j = \sigma(\rho^{j-1} x_0) \sigma(\rho^{j-2} x_0) \cdots \sigma(x_0)
.
\end{gather}
Permutation $\xi$ equals to $\xi_l$.
As $(x_j, y_j) = (\rho^j x_0, \xi_j y_0)$,
$c$ is uniquely determined by $(x_0, y_0)$ for
fixed $\rho$, $d$ and $\sigma$.
As $r = \Abs{c}$, we get $x_0 = x_r = \rho^r x_0$ and
$m := r/l$ is a positive integer with $y_{m l} = y_0$.
From the periodicity of $x_j$ we find $\xi_{i l + j} = \xi_j \xi_l^i$.
As $(x_0, y_0) < (x_{i l}, y_{i l}) = (x_0, y_{i l})$ for $0 < i < m$,
we get $y_0 < y_{i l}$.
When we define sequence $e := (y_0, y_{l}, y_{2 l}, ..., y_{(m-1) l})$,
$e$ is a cycle of $\xi_l$ satisfying $\Abs{c} = r = l m = \Abs{d} \Abs{e}$.
Now we define $\psi$ by $\psi(c) = e$.
We prove $\psi$ is a bijection.
We assume that $c' \in \Space{C}(\rho, \sigma, d)$ satisfy $e = \psi(c')$.
When $(x_0', y_0') = \min(c')$ is the minimum element,
$x_0' = x_0 = \min(d)$ and $y_0' = y_0 = \min(e)$.
Since $c'$ is uniquely determined by $(x_0', y_0') = (x_0, y_0)$,
we obtain $c = c'$ and $\psi$ is an injection.
Now we take $e \in \Cycle(\xi)$ arbitrarily
and $y_0$ be the minimum element of $e$.
There is a cycle $c'$ in $\Space{C}(\rho, \sigma, d)$ 
including $(x, y_0)$ with some $x \in X$,
and then $c'$ satisfies $\psi(c') = e$.
This means that $\psi$ is a surjection and then
$\psi$ is a bijection.
\end{proof}

\begin{Lemma} \label{lemma:zetaoncx}
Let $(\Gamma_X, X)$, $(\Gamma_Y, Y)$ be two permutation groups,
and fixed $\rho \in \Gamma_X$ and $d \in \Cycle(\rho)$.
Then for $(\rho, \sigma) \in \Composition{\Gamma_X}{\Gamma_Y}$
\begin{align} \label{eq:zetafixcx}
\sum_{\sigma_d \in \Map(d, \Gamma_Y)} \;
  \zeta((\rho, \sigma_d); s)
= \Abs{\Gamma_Y}^{\Abs{d}-1} 
  \sum_{\xi \in \Gamma_Y} 
  \zeta(\xi; s_{(\Abs{d})})
,
\end{align}
where $s_{(k)}$ is defined by
\begin{gather} \label{eq:sksubser}
s_{(k)} := (s_{k}, s_{2 k}, s_{3 k}, ...)
,\qquad
(s_{(k)})_j = s_{j k}
.
\end{gather}
\end{Lemma}

\begin{proof}
Let $A$ be the left-hand side of equation (\ref{eq:zetafixcx}).
We apply Lemma \ref{lemma:wreathcycle} (ii) to the
wreath product
$(\Composition{\Generate{\rho}}{\Gamma_Y}, d \times Y)$
and obtain surjection
$\varphi : \Map(d, \Gamma_Y) \rightarrow \Map(\Cycle(\rho), \Gamma_Y)$
with (\ref{eq:varphisurj}).
\begin{align} \label{eq:prodcyclxi0}
A &
=
\sum_{\sigma_d \in \Map(d, \Gamma_Y)} \;
\sum_{\xi \in \Gamma_Y} \;
  \delta\Bigl(\xi = \varphi(\sigma_d)\Bigr)
  \prod_{c \in \Space{C}(\rho, \sigma_d, d)}
  s_{\Abs{c}}
.
\end{align}
We can replace the summation over $\Space{C}(\rho, \sigma_d, d)$ 
by one over $\Cycle(\varphi(\sigma_d))$
using \ref{lemma:wreathcycle} (iii).
\begin{align} \label{eq:prodcyclxi}
A &
=
\sum_{\sigma_d \in \Map(d, \Gamma_Y)} \;
\sum_{\xi \in \Gamma_Y} \;
  \delta\Bigl(\xi = \varphi(\sigma_d)\Bigr)
  \prod_{e \in \Cycle(\xi)}
  s_{\Abs{d} \Abs{e}}
.
\end{align}
Since
the condition inside $\delta$-function is rewritten 
with Eq. (\ref{eq:varphisurj}) as
$\sigma_d(x_0) = 
[\sigma_d(x_{l-1}) \sigma_d(x_{l-2}) \cdots \sigma_d(x_1)]^{-1}
\xi$
.
Thus $\sigma_d(x_0)$ is expressed by other elements
of $\sigma_d$ and by $\xi$,
we can eliminate $\sigma_d(x_0)$ using $\delta$-function
and trivially sum up for other elements of $\sigma_d$.
W obtain
\begin{align} \label{eq:prodcyclxi2}
A &
=
\Abs{\Gamma_Y}^{\Abs{d}-1}
\sum_{\xi \in \Gamma_Y} \;
  \prod_{e \in \Cycle(\xi)}
  s_{\Abs{d} \Abs{e}}
.
\end{align}
\end{proof}

Now we introduce a notation of substitution for variables by polynomials.
Let $M$ be a sufficiently large integer and
$s = (s_1, s_2, s_3, ..., s_M)$ and
$t = (t_1, t_2, t_3, ..., t_M)$ be two independent sequences
of variables.
Let's take polynomial $f$ of $t$ and $g$ of $s$:
\begin{gather*}
f(t) = f(t_1, t_2, ...)
,\qquad
g(s) = g(s_1, s_2, ...)
.
\end{gather*}
For fixed integer $k > 0$,
we denote by $g(s_{(k)})$, as in Eq. (\ref{eq:sksubser}),
a polynomial which is obtained
by replacing all $s_j$ in $g(s)$ by $s_{j k}$.
Polynomial $f$ with $t_k$ replaced by $g(s_{(k)})$ is 
denoted by
\begin{gather}
\Substvs{f(t)}{g(s_{(k)})}{t_k}
= f(g(s_{(1)}), g(s_{(2)}), ...) 
.
\end{gather}

\begin{Theorem} \label{theorem:zwreath}
For two permutation groups
$(\Gamma_X, X)$ and $(\Gamma_Y, Y)$,
the cycle index of 
$(\Composition{\Gamma_X}{\Gamma_Y}, X \times Y)$ 
is given by
\begin{gather} \label{eq:zreath}
Z(\Composition{\Gamma_X}{\Gamma_Y}; s) = 
\Substvs{Z(\Gamma_X; t)}{Z(\Gamma_Y; s_{(k)})}{t_{k}}
.
\end{gather}
\end{Theorem}

\begin{proof}
Since $\Composition{\Gamma_X}{\Gamma_Y}$ is isomorphic to
$\Gamma_X \times \Map(X, \Gamma_Y)$,
\begin{align*}
Z(\Composition{\Gamma_X}{\Gamma_Y}; s) &
=
\frac{1}{\Abs{\Gamma_X} \Abs{\Gamma_Y}^{\Abs{X}}}
    \sum_{\rho \in \Gamma_X}
    \sum_{\sigma \in \Map(X, \Gamma_Y)}
    \zeta((\rho, \sigma); s)
.
\end{align*}
By Lemma \ref{lemma:wreathcycle} (i)
the projection $\pi_X(c)$ of
$c \in \Cycle((\rho, \sigma))$ onto the $X$-axis
is an element of
$\Cycle(\rho)$.
We divide the domain of $\sigma$ into partition $\Cycle(\rho)$ of $X$.
\begin{align*}
Z(\Composition{\Gamma_X}{\Gamma_Y}; s) &
=
\frac{1}{\Abs{\Gamma_X} \Abs{\Gamma_Y}^{\Abs{X}}}
    \sum_{\rho \in \Gamma_X}
    \prod_{d \in \Cycle(\rho)}
    \sum_{\sigma_d \in \Map(d, \Gamma_Y)}
    \zeta((\rho, \sigma_d); s)
.
\end{align*}
By Lemma \ref{lemma:zetaoncx} we obtain:
\begin{align*}
Z(\Composition{\Gamma_X}{\Gamma_Y}; s) &
=
\frac{1}{\Abs{\Gamma_X} \Abs{\Gamma_Y}^{\Abs{X}}}
    \sum_{\rho \in \Gamma_X}
    \prod_{d \in \Cycle(\rho)}
    \Bigl[
    \Abs{\Gamma_Y}^{\Abs{d}-1}
    \sum_{\xi\in\Gamma_Y}
    \zeta(\xi; s_{(\Abs{d})})
    \Bigr]
\\ &
=
\frac{1}{\Abs{\Gamma_X}}
    \sum_{\rho \in \Gamma_X}
    \prod_{d \in \Cycle(\rho)}
    \Bigl[
    \frac{1}{\Abs{\Gamma_Y}}
    \sum_{\xi\in\Gamma_Y}
    \zeta(\xi; s_{(\Abs{d})})
    \Bigr]
\\ &
=
\frac{1}{\Abs{\Gamma_X}}
    \sum_{\rho \in \Gamma_X}
    \prod_{d \in \Cycle(\rho)}
    \;
    Z(\Gamma_Y; s_{(\Abs{d})})
\\ &
=
\Substvs{Z(\Gamma_X; t)}{Z(\Gamma_Y; s_{(k)})}{t_k}
.
\end{align*}
\end{proof}

\ITEMT{Permutation of maps}:
For $(\Gamma_X, X)$ and $(\Gamma_Y, Y)$ be two permutation
groups,
we define a new permutation group 
$(\Gamma_X \times \Gamma_Y, \Map(X, Y))$.
The action of
$\gamma = (\alpha, \beta) \in \Gamma_X \times \Gamma_Y$
on
$f \in \Map(X, Y)$ is defined by:
\begin{gather} \label{eq:permmap}
\gamma f = \beta f \alpha^{-1}
.
\end{gather}
That is, $(\gamma f)(x) = \beta f(\alpha^{-1} x)$ for any $x \in X$.
As a special case,
a permutation group
$(\Gamma_X \times \Gamma_Y, \Bij(X, Y))$ is defined.

\ITEMT{The number of $\Gamma$-orbits}

The following lemma is also basic in group theory.

\begin{Lemma}[Cauchy-Frobenius-Burnside] \label{lemman:burnside}
Let $(\Gamma, X)$ be a permutation group.
Then the number of $\Gamma$-orbits equals to
\begin{gather} \label{eq:burnside}
\Abs{X / \Gamma} 
= \frac{1}{\Abs{\Gamma}} \sum_{x \in X} \Abs{\Stab_\Gamma(x)}
= \frac{1}{\Abs{\Gamma}} \sum_{\gamma \in \Gamma} \Abs{\Fix_X(\gamma)}
,
\end{gather}
where $\Fix_X(\gamma)$ is defined by:
\begin{gather}
\Fix_X(\gamma) := \SetIn{x \in X}{\gamma x = x}
.
\end{gather}
\end{Lemma}
\begin{proof}
We use identity:
\begin{align*}
N &
:= \sum_{\gamma \in \Gamma} \Abs{\Fix_X(\gamma)} 
= \sum_{\gamma \in \Gamma} \sum_{x \in X} \delta\Bigl(\gamma x = x\Bigr)
= \sum_{x \in X} \Abs{\Stab_\Gamma(x)}
.
\end{align*}
Using Eq. (\ref{eq:orbitstab}) and
dividing $X$ into $\Gamma$-orbits $X/\Gamma$:
\begin{align*}
N = \sum_{x \in X} \frac{\Abs{\Gamma}}{\Abs{\Gamma x}}
= \sum_{Z \in X/\Gamma} \; \sum_{x \in Z} \frac{\Abs{\Gamma}}{\Abs{Z}}
= \Abs{\Gamma} \sum_{Z \in X/\Gamma} 1
= \Abs{\Gamma} \cdot \Abs{X/\Gamma}
.
\end{align*}
Then we obtain Eq. (\ref{eq:burnside}).
\end{proof}

\ITEMT{Operator $\Capop_s$} :
We introduce a binary operator  $\Capop_s$ between two polynomials
of variable sequence $s$
(this operator is denoted by ``$\Omega$'' in 
\cite{Redfield1927} and by ``$\cap$'' in \cite{HR1973}.)
For two monomials of $s$, $\Capop_s$ is defined by:
\begin{align} \label{eq:capop}
(s_1^{i_1} \cdots s_{m}^{i_m}) \Capop_s
(s_1^{j_1} \cdots s_{m}^{j_m})
= \delta_{i_1, j_1} \cdots \delta_{i_m, j_m}
  \prod_{k=1}^m  j_k! \, k^{j_k}
\end{align}
This operator is 
extended between two polynomials as a bilinear operator.
Using Eqs. (\ref{eq:zetagamma}) and (\ref{eq:zetaeta})
for permutations $\alpha$ and $\beta$,
we obtain:
\begin{align} \label{eq:zetaalpbet}
\zeta(\alpha; s) \Capop_s \zeta(\beta; s)
= \delta\Bigl(\nu(\alpha) = \nu(\beta)\Bigr) \;
  \eta(\nu(\alpha))
.
\end{align}

\begin{Lemma} \label{th:bijpargelem}
Let $(\Gamma_X, X)$ and $(\Gamma_Y, Y)$ be permutation groups,
and $(\Gamma_X \times \Gamma_Y, \Bij(X, Y))$ be the permutation
group on the set of bijections from $X$ to $Y$.
Then for any $(\alpha, \beta) \in (\Gamma_X, \Gamma_Y)$
\begin{gather} \label{eq:fixabcapop}
\Abs{\Fix_{\Bij(X, Y)}((\alpha,\beta))} 
= \zeta(\alpha; s) \Capop_s \zeta(\beta; s)
.
\end{gather}
\end{Lemma}

\begin{proof}
Let $f \in \Fix_{\Bij(X, Y)}((\alpha, \beta))$.
This means $\beta f = f \alpha$.
Repeating this operation $k$ times 
we obtain $\beta^k f = f \alpha^{k}$.
For $c \in \Cycle(\alpha)$, $\Abs{c}=l$ and $x \in c$
we have $\alpha^l x = x$ and $\beta^l f(x) = f(x)$.
As $f$ is a bijection,
the cycle $d \in \Cycle(\beta)$ including $f(x)$
satisfies $\Abs{c} = \Abs{d}$.
Then we obtain $\nu(\alpha) = \nu(\beta)$.
This fact corresponds to the $\delta$-function in 
Eq. (\ref{eq:zetaalpbet}).

Now we assume $\nu(\alpha) = \nu(\beta)$ and
fix $f_0 \in \Fix_{\Bij(X, Y)}((\alpha, \beta))$.
For another $f \in \Fix_{\Bij(X, Y)}((\alpha, \beta))$,
we have $\alpha = f^{-1} \beta f = f_0^{-1} \beta f_0$.
Taking $\gamma = f f_0^{-1}$,
we obtain $\beta = \gamma \beta \gamma^{-1}$.
This means that $I_\gamma \in \Stab_{\Inn \Sym(Y)}(\beta)$.
We define a mapping 
\begin{gather*}
\phi : 
  \Fix_{\Bij(X, Y)}((\alpha, \beta)) \rightarrow 
  \Stab_{\Inn \Sym(Y)}(\beta);\;
  f \mapsto I_{\gamma}.
\end{gather*}
It is easy to show $\phi$ is a bijection from the relation
$\gamma f_0 = f$.
Thus we obtain
$\Abs{\Fix_{\Bij(X, Y)}((\alpha, \beta))} = \Abs{\Stab_{\Inn \Sym(Y)}(\beta)}$.
Combining with Eq. (\ref{eq:stabsn}) and comparing with
Eq. (\ref{eq:zetaalpbet}), we obtain Eq. (\ref{eq:fixabcapop}).
\end{proof}

\begin{Theorem} \label{th:bijpargroup}
For a permutation group $(\Gamma_X \times \Gamma_Y, \Bij(X, Y))$ 
constructed from two permutation groups 
$(\Gamma_X, X)$ and $(\Gamma_Y, Y)$,
the number of the orbits is calculated by:
\begin{gather}
\Abs{\Bij(X, Y)/ \Gamma_X\times \Gamma_Y} 
= Z(\Gamma_X; s) \Capop_s Z(\Gamma_Y; s)
.
\end{gather}
\end{Theorem}

\begin{proof}
From Lemma \ref{th:bijpargelem} and \ref{lemman:burnside},
we obtain:
\begin{align*}
\Abs{\Bij(X, Y)/ \Gamma_X\times \Gamma_Y}  &
= \frac{1}{\Abs{\Gamma_X \times \Gamma_Y}}
  \sum_{(\alpha, \beta) \in \Gamma_X \times \Gamma_Y}
   \zeta(\alpha; s) \Capop_s \zeta(\beta; s)
\\ &
= \frac{1}{\Abs{\Gamma_X}\cdot\Abs{\Gamma_Y}}
  \sum_{\alpha \in \Gamma_X}
  \sum_{\beta \in \Gamma_Y}
   \zeta(\alpha; s) \Capop_s \zeta(\beta; s)
\\ &
= Z(\Gamma_X; s) \Capop_s Z(\Gamma_Y; s)
.
\end{align*}
\end{proof}

\NEWPAGE
\subsection{A Generalization of Cycle index}

Here we generalize cycle index.
At first we generalize permutation group.

\ITEMT{I-partition and I-permutation group} :
Here we consider a permutation group $(\Gamma_X, X)$.
We call a partition of $X$
\begin{gather}
(X^{(j)}) = (X^{(1)}, X^{(2)}, ..., X^{(p)})
\end{gather}
\DefTermE{I-partition} when
$\Gamma_X$ keeps each $X^{(j)}$ invariant
($\Gamma_X X^{(j)} \subset X^{(j)}$).
We call $p$ the length of the I-partition.
Each of $X^{(j)}$ is a union of several orbits of $\Gamma_X$.
A permutation acting on $X^{(j)}$ obtained by 
limiting domain of $\gamma \in \Gamma_X$ to $X^{(j)}$
is denoted by $\gamma^{(j)} := \gamma|X^{(j)}$.
In the sequel, we identify 
$\gamma \in \Gamma_X$ with
$(\gamma^{(1)}, \gamma^{(2)}, ..., \gamma^{(p)})$.
Each pair 
$(\Gamma_X^{(j)}:= \SetIn{\gamma^{(j)}}{\gamma \in \Gamma},\; X^{(j)})$
forms a permutation group.
We call the permutation group
$(\Gamma_X, X)$ combined with 
$(\Gamma_X^{(1)}, X^{(1)}), ... ,
 (\Gamma_X^{(p)}, X^{(p)})$
an \DefTermE{I-permutation group} and denote it by
$(\Gamma_X, X, (X^{(j)}))$.

\ITEMT{$I$-direct sum of two permutation groups} :
For two permutation groups $(\Gamma_X, X)$, $(\Gamma_Y, Y)$,
\begin{gather}
(\Gamma_Z, Z, (Z^{(j)}))=(\Gamma_X \DSum \Gamma_Y, X + Y, (X, Y))
\end{gather}
is a I-permutation group
with $Z^{(1)} = X$ and $Z^{(2)} = Y$.
We call this construction of I-permutation group
\DefTermE{I-direct sum}.

\ITEMT{Direct sum of two I-permutation groups} :
Let 
$(\Gamma_X, X, (X^{(j)}))$ and $(\Gamma_Y, Y, (Y^{(k)}))$\;
($X \cap Y = \emptyset)$
be two I-permutation groups and assume $X \cap Y = \emptyset$.
We get another I-permutation group
$(\Gamma_X \DSum \Gamma_Y, X + Y, (X^{(j)}, Y^{(k)}))$.
We call this construction \DefTermE{direct sum}.

\ITEMT{Wreath product of a permutation group and an I-permutation group} :
From permutation group $(\Gamma_X, X)$ and
I-permutation group $(\Gamma_Y, Y, (Y^{(j)}))$,
we construct the
wreath product $(\Gamma_X [ \Gamma_Y ], X \times Y)$.
Clearly $Z^{(j)} = X \times Y^{(j)}$ is a partition of $Z=X \times Y$.
It is easy to see $\Gamma_X [ \Gamma_Y ] Z^{(j)} \subset Z^{(j)}$.
Thus
$(\Gamma_X [ \Gamma_Y ], X \times Y, (X \times Y^{(j)}))$
is a I-permutation group.
We call this construction 
\DefTermE{wreath product} of a permutation
group and an I-permutation group.

\ITEMT{Mapping between two I-permutation groups} :
Let $(\Gamma_X, X, (X^{(k)}))$ and $(\Gamma_Y, Y, (Y^{(k)}))$ 
be two I-permutation groups of the same length $p$.
We define
\begin{align}
M^{(k)} &= \Map(X^{(k)}, Y^{(k)})
\qquad(k=1, 2, ..., p)
,\\
M &= M^{(1)} \times M^{(2)} \times \cdots \times M^{(p)}
.
\end{align}
Set $M$ is a subset of $\Map(X, Y)$ and
its element $f \in M$ is represented by
$f = (f_1, f_2, ..., f_p)\;(f_j \in \Map(X^{(j)}, Y^{(j)}))$.
The action of $f$ to $x \in X^{(j)}$ is 
\begin{gather}
f(x) = (f_1, f_2, ..., f_p)(x) = f_j(x)
.
\end{gather}
Let $f = (f_1, f_2, ..., f_p) \in M$ and
$(\alpha, \beta) \in \Gamma_X \times \Gamma_Y$ with
$\alpha=(\alpha^{(1)}, \alpha^{(2)}, ..., \alpha^{(p)})$,
$\beta=(\beta^{(1)}, \beta^{(2)}, ..., \beta^{(p)})$.
We define action of $\Gamma_X \times \Gamma_Y$ on $M$ by
\begin{gather}
(\alpha, \beta) f 
= (\beta^{(1)} f_1 \circ {\alpha^{(1)}}^{-1},\;
   \beta^{(2)} f_2 \circ {\alpha^{(2)}}^{-1},\; ..., \;
   \beta^{(p)} f_p \circ {\alpha^{(p)}}^{-1})
.
\end{gather}
In this way a permutation group
$(\Gamma_X \times \Gamma_Y, M)$ is defined.

We similarly define a permutation group replacing
$\Map(X^{(j)}, Y^{(j)})$ by
$\Bij(X^{(j)}, Y^{(j)})$.
With
\begin{align}
B^{(k)} &= \Bij(X^{(k)}, Y^{(k)})
\qquad(k=1, 2, ..., p)
,\\
B &= B^{(1)} \times B^{(2)} \times \cdots \times B^{(p)}
,
\end{align}
we obtain a permutation group $(\Gamma_X \times \Gamma_Y, B)$.

\ITEMT{Generalized cycle index} :
Now we define cycle index for I-permutation group
$\Space{G}_X = (\Gamma_X, X, (X^{(j)}))$.
Let $p$ be the length of $\Space{G}_X$.
For each cycle $c \in \Cycle(\gamma)$, there is a unique $j$
such that $c \subset X^{(j)}$.
Then $c \in \Cycle(\gamma^{(j)})$,
and we have
\begin{gather} \label{eq:cyclesumj}
\Cycle(\gamma) = \sum_{i=1}^p \Cycle(\gamma^{(j)}) 
, \qquad
\Cycle(\gamma^{(j)}) = \Cycle(\gamma) \cap X^{(j)}
,
\end{gather}
where summation indicates disjoint union of sets.
We allocate variable sequence 
$s^{(j)} = (s_1^{(j)}, s_2^{(j)}, ...)$ 
to each $(\Gamma^{(j)},\; X^{(j)})$
and denote the family of them by
$\tilde{s} = (s^{(1)}, s^{(2)}, ..., s^{(p)})$.
We define a monomial $\tilde{\zeta}$ 
of $\tilde{s}$ for I-permutation group by:
\begin{align} \label{def:tildezeta}
\tilde{\zeta}(\gamma; \tilde{s}) &
:= \prod_{j=1}^p \zeta(\gamma^{(j)}; s^{(j)})
= \prod_{j=1}^p \prod_{c \in \Cycle(\gamma^{(j)})} s_{\Abs{c}}^{(j)}
.
\end{align}
We define the cycle index of I-permutation group by:
\begin{gather}  \label{def:zppermset}
Z(\Space{G}_X; \tilde{s})
:= \frac{1}{\Abs{\Gamma_X}} \sum_{\gamma \in \Gamma_X}
    \tilde{\zeta}(\gamma; \tilde{s})
.
\end{gather}

\Item Example

We look at
$\Gamma = \Set{\Id, a, b, a b}$, $a^2 = b^2 = (a b)^2 = \Id$,
which is Klein's four group $V_4$.
We obtain the following permutation groups:
\begin{enumerate}
\item
Let $X = \Set{1, 2, 3, 4}$ and define permutation group by
$(\Gamma_X, X)$, $\Gamma_X \simeq \Gamma$:
\begin{gather*}
a \rightarrow (1\; 2)
, \quad
b \rightarrow (3\; 4)
, \quad
a b \rightarrow (1\; 2) (3\; 4)
.
\end{gather*}
The cycle index of this permutation group is:
\begin{gather*}
Z(\Gamma_X, X; s)
= \frac{1}{4} ( s_1^2 + s_2 )^2
= Z(S_2; s)^2
.
\end{gather*}
With a I-partition $(X^{(1)}, X^{(2)})$,
$X^{(1)} = \Set{1, 2}$, $X^{(2)} = \Set{3, 4}$,
we obtain
I-permutation group $\Space{G}_X = (\Gamma_X, X, (X^{(j)}))$.
Here
$\Gamma_X^{(1)} \simeq \Gamma_X^{(2)} \simeq S_2$.
With $u = s^{(1)}$, $v = s^{(2)}$,
the cycle index becomes
\begin{align*}
Z(\Space{G}_X; \tilde{s}) &
= \frac{1}{4} \Bigl[ u_1^2 + u_2\Bigr]
              \Bigl[ v_1^2 + v_2\Bigr]
\\ &
= Z(S_2; u) \, Z(S_2; u)
.
\end{align*}

\item
With
$Y = \Set{1, 2, 3, 4, 5, 6}$, we get permutation group
$(\Gamma_Y, Y)$, $\Gamma_Y \simeq \Gamma$
by setting
\begin{gather*}
a \rightarrow (1\; 2) (5\; 6)
, \quad
b \rightarrow (3\; 4) (5\; 6)
, \quad
a b \rightarrow (1\; 2) (3\; 4)
.
\end{gather*}
The cycle index of this permutation group is:
\begin{gather*}
Z(\Gamma_Y, Y; s)
= \frac{1}{4} s_1^2 ( 3 s_2^2 + s_1^4)
.
\end{gather*}
With I-partition $(Y^{(1)}, Y^{(2)})$, 
$Y^{(1)} = \Set{1, 2, 3, 4}$, $Y^{(2)} = \Set{5, 6}$,
we obtain
I-permutation group $\Space{G}_Y = (\Gamma_Y, Y, (Y^{(j)}))$.
Here
$\Gamma_Y^{(1)} \simeq V_4$, $\Gamma_Y^{(2)} \simeq S_2$.
With $u = s^{(1)}$, $v = s^{(2)}$,
the cycle index becomes
\begin{gather*}
Z(\Space{G}_Y; \tilde{s}) 
= \frac{1}{4} ( u_2^2 v_1^2 + 2 u_2 u_1^2 v_2 + u_1^4 v_1^2 )
.
\end{gather*}
In this case the cycle index does not factorize.

\end{enumerate}

\begin{Theorem} \label{theorem:multggi}
Let $\Space{G}_Z$ be the I-direct sum of
$(\Gamma_X, X)$ and $(\Gamma_Y, Y)$:
\begin{gather*}
\Space{G}_Z 
= (\Gamma_X \DSum \Gamma_Y, X + Y, (X, Y))
.
\end{gather*}
Then with a family of two variable sequences
$\tilde{s} = (s^{(1)}, s^{(2)})$,
\begin{gather}
Z(\Space{G}_Z; \tilde{s})
= Z(\Gamma_X; s^{(1)}) \; Z(\Gamma_Y; s^{(2)})
.
\end{gather}
\end{Theorem}

\begin{proof}
From the definition 
Eq. (\ref{def:tildezeta})
of $\tilde{\zeta}$,
we obtain
\begin{align*}
Z(\Space{G}_Z; \tilde{s}) &
= \frac{1}{\Abs{\Gamma_X} \Abs{\Gamma_Y}} 
   \sum_{\alpha  \in \Gamma_X} 
   \sum_{\beta \in \Gamma_Y}
    \zeta(\alpha; s^{(1)})
    \zeta(\beta; s^{(2)})
\\ &
= Z(\Gamma_Z^{(1)}; s^{(1)}) \; Z(\Gamma_Z^{(2)}; s^{(2)})
.
\end{align*}
\end{proof}

\begin{Theorem} \label{theorem:multiii}
For the direct sum
\begin{gather*}
\Space{G}_Z 
= (\Gamma_X \DSum \Gamma_Y, X + Y, (X^{(j)} + Y^{(j)}))
\end{gather*}
of two I-permutation groups
$\Space{G}_X = (\Gamma_X, X, (X^{(j)}))$ and
$\Space{G}_Y = (\Gamma_Y, Y, (Y^{(j)}))$,
\begin{align*}
Z(\Space{G}_Z; \tilde{s}) &
= Z(\Space{G}_X; \tilde{s})  \;
  Z(\Space{G}_Y; \tilde{s}) 
.
\end{align*}
\end{Theorem}

\begin{proof}
From the definition and Eq. (\ref{eq:zetaprod}) we obtain
\begin{align*}
Z(\Space{G}_Z; \tilde{s}) &
= \frac{1}{\Abs{\Gamma_X} \Abs{\Gamma_Y}} 
   \sum_{(\alpha, \beta) \in \Gamma_X\times \Gamma_Y} 
   \prod_{j=1}^p \zeta((\alpha^{(j)}, \beta^{(j)}); s^{(j)})
\\ &
= \frac{1}{\Abs{\Gamma_X} \Abs{\Gamma_Y}} 
   \sum_{\alpha \in \Gamma_X} 
   \sum_{\beta \in \Gamma_Y} 
   \prod_{j=1}^p 
      \zeta(\alpha^{(j)}; s^{(j)}) \;
      \zeta(\beta^{(j)}; s^{(j)})
\\ &
=
Z(\Space{G}_X; \tilde{s}) \;
Z(\Space{G}_Y; \tilde{s}) 
.
\end{align*}
\end{proof}

\ITEMT{Wreath product}:
We consider the cycle index of the
wreath product 
$\Space{G}_Z
= (\Composition{\Gamma_X}{\Gamma_Y}, X \times Y, (X \times Y^{(j)}))$
of permutation group 
$(\Gamma_X,\; X)$ 
and I-permutation group
$\Space{G}_Y = (\Gamma_Y,\; Y,\; (Y^{(j)}))$.
Corresponding to $s_{(l)}$ in Eq. (\ref{eq:sksubser}),
we use family of variable sub-sequences
$\tilde{s}_{(k)} = (s_{(k)}^{(1)}, s_{(k)}^{(2)}, ...)$
of $\tilde{s} = (s^{(1)}, s^{(2)}, ...)$.
In a similar way of showing Eq. (\ref{eq:cyclesumj})
we obtain
\begin{gather}
\begin{split}
\Cycle((\rho, \sigma)) &= \sum_{j} \Cycle((\rho, \sigma^{(j)}))
,\\
\Cycle((\rho, \sigma^{(j)})) &= 
\Cycle((\rho, \sigma)) \cap X \times Y^{(j)}
.
\end{split}
\end{gather}
With these equations, one will confirm that 
Lemma \ref{lemma:wreathcycle} is still valid when
$(\Gamma_Y, Y)$ is replaced by $\Space{G}_Y$.
Lemma \ref{lemma:zetaoncx} is also valid when
$\zeta(\xi, s_{|d|})$ is replaced by 
$\tilde{\zeta}(\xi, \tilde{s}_{|d|})$:

\begin{Lemma} \label{lemma:tildezetaoncx}
Let $(\Gamma_X, X)$ be a permutation group and
$(\Gamma_Y, Y, (Y^{(j)}))$ be an I-permutation group,
and fix $\rho \in \Gamma_X$, $d \in \Cycle(\rho)$.
For $(\rho, \sigma) \in \Composition{\Gamma_X}{\Gamma_Y}$
\begin{gather} \label{eq:multzetafixcx}
\sum_{\sigma_d \in \Map(d, \Gamma_Y)} \;
  \tilde{\zeta}((\rho, \sigma_d); \tilde{s})
= \Abs{\Gamma_Y}^{\Abs{d}-1} 
  \sum_{\xi \in \Gamma_Y} 
  \tilde{\zeta}(\xi; \tilde{s}_{(\Abs{d})})
.
\end{gather}
\end{Lemma}
\begin{proof}
The proof is obtained as the same way as
the proof of Lemma \ref{lemma:zetaoncx}
by replacing
\begin{gather}
\prod_{c \in \Space{C}(\rho, \sigma_d, d)} s_{\Abs{c}}
\Longrightarrow
\prod_j
\prod_{c \in \Space{C}(\rho, \sigma_d, d) \cap X \times Y^{(j)}} 
 s_{\Abs{c}}^{(j)}
\end{gather}
in Eq. (\ref{eq:prodcyclxi0})
and
\begin{gather}
\prod_{e \in \Cycle(\xi)} s_{|d| |e|}
\Longrightarrow
\prod_{j} \prod_{e \in \Cycle(\xi^{(j)})} s_{|d| |e|}^{(j)}
\end{gather}
in Eq.s (\ref{eq:prodcyclxi}) and (\ref{eq:prodcyclxi2}).
\end{proof}

The cycle index of $\Space{G}_Z$ is calculated with the following
theorem.
Its proof is just the same as of Theorem \ref{theorem:zwreath}.

\begin{Theorem} \label{theorem:multwreath}
For the wreath product 
\begin{gather}
\Space{G}_Z
= (\Composition{\Gamma_X}{\Gamma_Y}, X \times Y, (X \times Y^{(j)}))
\end{gather}
of permutation group $(\Gamma_X,\; X)$ and 
I-permutation group
$\Space{G}_Y = (\Gamma_Y,\; Y,\; (Y^{(j)}))$,
\begin{gather}
Z(\Space{G}_Z; \tilde{s})
= \BigSubstvs{Z(\Gamma_X; t)}{
    Z(\Space{G}_Y; \tilde{s}_{(l)})}{t_l}
.
\end{gather}
\end{Theorem}

\ITEMT{Generalized operator $\Capop_{\tilde{s}}$}:
\begin{Lemma} \label{th:mulbijpargelem}
Let 
$\Space{G}_X = (\Gamma_X, X, (X^{(j)}))$ and
$\Space{G}_Y = (\Gamma_Y, Y, (Y^{(j)}))$
be two I-permutation groups
of the same length $p$,
$B = \prod_{j=1}^p \Bij(X^{(j)}, Y^{(j)})$,
and
$s^{(j)} = (s_{1}^{(j)}, s_{2}^{(j)}, ...)\;(j=1, 2, ..., p)$ be
variable sequences.
Then
\begin{gather}
\Abs{\Fix_{B}(\alpha,\beta)} 
= \prod_{j=1}^p 
   \zeta(\alpha^{(j)}; s^{(j)}) \Capop_{s^{(j)}} \zeta(\beta^{(j)}; s^{(j)})
\end{gather}
for all $(\alpha, \beta) \in \Space{G}_X \times \Space{G}_Y$.
\end{Lemma}

\begin{proof}
We prove
\begin{gather} \label{eq:fixbfixprod}
\Fix_{B}(\alpha,\beta) =
\prod_j \Fix_{\Bij(X^{(j)}, Y^{(j)})}(\alpha^{(j)}, \beta^{(j)})
.
\end{gather}
Then the proof completes with 
Eq. (\ref{eq:fixabcapop}).
Let $f = (f_1, f_2, ..., f_p) \in B$.
Condition of $f \in \Bij(X^{(j)}, Y^{(j)})$ is
\begin{align*}
(\alpha, \beta) f &
= ( (\alpha, \beta) f_1,
    (\alpha, \beta) f_2, ...
    (\alpha, \beta) f_p)
\\ &
= ( (\alpha^{(1)}, \beta^{(1)}) f_1,
   (\alpha^{(2)}, \beta^{(2)}) f_2, ...
   (\alpha^{(p)}, \beta^{(p)}) f_p)
\\ &
= (f_1, f_2, ..., f_p) = f
.
\end{align*}
This condition is equivalent to 
$f_j \in \Fix_{\Bij(X^{(j)}, Y^{(j)})}(\alpha^{(j)}, \beta^{(j)})$
for all $j$.
Thus Eq. (\ref{eq:fixbfixprod}) is proved.
\end{proof}

For a family of variable sequences
$\tilde{s} = (s^{(j)})$, we denoted the repeated applications of
$\Capop_{s^{(j)}}$ over $j$ by
$\Capop_{\tilde{s}} 
  := \Capop_{s^{(1)}}\Capop_{s^{(2)}}\cdots\Capop_{s^{(p)}}$.
When $f$ is a polynomial of $s^{(i)}$ and
$g$ is of $s^{(j)}$,
we obtain
\begin{gather*}
f(s^{(i)}) \Capop_{\tilde{s}}\, g(s^{(j)}) 
= \delta(i = j)\; f(s^{(i)}) \Capop_{s^{(i)}}\, g(s^{(i)}) 
.
\end{gather*}

\begin{Theorem} \label{th:multibijpargroup}
For two I-permutation groups
$\Space{G}_X = (\Gamma_X, X, (X^{(j)}))$ and
$\Space{G}_Y = (\Gamma_Y, Y, (Y^{(j)}))$
of the same length $p$, and for
$(\Gamma_X \times \Gamma_Y, B)$ with
$B = \prod_{j=1}^p \Bij(X^{(j)}, Y^{(j)})$,
\begin{gather}
\Abs{B/\Space{G}_X\times \Space{G}_Y} 
= Z(\Space{G}_X; \tilde{s} ) \Capop_{\tilde{s}} \, Z(\Space{G}_Y; \tilde{s} )
.
\end{gather}
\end{Theorem}

\begin{proof}
Form Lemmas \ref{th:mulbijpargelem} and \ref{lemman:burnside},
we obtain
\begin{align*}
\text{LHS} &
= \frac{1}{\Abs{\Gamma_X \times \Gamma_Y}}
  \sum_{(\alpha, \beta) \in \Gamma_X \times \Gamma_Y}
   \prod_{j=1}^p 
   \Bigl(
   \zeta(\alpha^{(j)}; s^{(j)}) \Capop_{s^{(j)}} \zeta(\beta^{(j)}; s^{(j)})
   \Bigr)
\\ &
= \frac{1}{\Abs{\Gamma_X}\cdot\Abs{\Gamma_Y}}
  \Bigl(
   \sum_{\alpha \in \Gamma_X}
   \prod_{j=1}^p 
   \zeta(\alpha^{(j)}; s^{(j)}) 
  \Bigr)
  \Capop_{\tilde{s}}
  \Bigl(
  \sum_{\beta \in \Gamma_Y}
  \prod_{i=1}^p 
  \zeta(\beta^{(i)}; s^{(i)})
  \Bigr)
\\ &
= Z(\Space{G}_X; \tilde{s}) \Capop_{\tilde{s}} Z(\Space{G}_Y; \tilde{s})
.
\end{align*}
\end{proof}

\NEWPAGE

\section{Proof of Theorem \ref{theorem:allfromconnected}}
\label{sect:conproof}

The purpose of this appendix is to prove the following
equation in Theorem \ref{theorem:allfromconnected}:
\begin{gather} \tag{\ref{eq:allfromconnected}}
F(a) = \sum_{\sigma \in L(a)} \prod_{b \in M(a)} 
       \Binom{F_C(b) + \sigma(b) - 1}{\sigma(b)} 
.
\end{gather}
We first introduce some notation.

\ITEMT{Partitions} :
For a non-negative integer array 
$a = (a_1, a_2, ..., a_r) \in \SetInteger^{r}_{\geq 0}$
we have defined $M(a)$ and $L(a)$ 
by Eqs. (\ref{def:maintv}) and (\ref{def:laintv}).
Here we add another set:
\begin{align}
P(a) &
:= \BigSetIn{\Set{b_j} \subset M(a)}{\sum_{j} b_j = a}
.
\end{align}
An element of $P(a)$ simply represents a partition of $a$ and
$L(a)$ provides another representation of the partition.

For a node-classification
$\Classes = (\Classes_1, \Classes_2, ..., \Classes_r)$
we define
\begin{align}
M(\Classes) &
:= \SetIn{\Space{E}=(\Space{E}_1, \Space{E}_2, ..., \Space{E}_r)
         }{\Space{E}_i \subset \Classes_i\;(i=1,...,r)}
\end{align}
We call a finite subset $\Set{\Space{D}_j}$ of $M(\Classes)$ 
\begin{gather*}
\Set{\Space{D}_j} 
= \Set{\Space{D}_1, \Space{D}_2, ..., \Space{D}_s}
,\qquad
\Space{D}_j 
= \Set{(\Space{D}_{j})_1, (\Space{D}_{j})_2, ..., (\Space{D}_{j})_r}
\end{gather*}
a \DefTermE{partition} of $\Classes$ when the following conditions
are satisfied:
\begin{align}
(\Space{D}_{j})_i \cap (\Space{D}_{j'})_{i'} &
= \emptyset
\qquad(j \neq j' \text{ or } i \neq i')
,\\
\bigcup_{j=1}^s (\Space{D}_{j})_i &
= \Classes_i
\qquad(i = 1, 2, ..., r)
.
\end{align}
We define the set $P(\Classes)$ of all partitions of $\Classes$ by:
\begin{align}
P(\Classes) &
:= \SetIn{\Set{\Space{D}_j} \subset M(\Classes),\;}{
          \Set{\Space{D}_j} \text{ is a partition of $\Classes$}}
.
\end{align}
We have defined a mapping $M(\Classes) \rightarrow M(\Abs{\Classes}):$\;
$\Abs{\Space{D}} := (\Abs{\Space{D}_1}, \Abs{\Space{D}_2}, ...,
\Abs{\Space{D}_r})$.
It relates two partitions $P(a)$ and $P(\Classes)$.
It is easy to confirm the following lemma.

\begin{Lemma} \label{lemma:papclasses}
There are following relations  $P(a)$ and $P(\Classes)$
with $a = \Abs{\Classes}$:
\begin{itemize}
\item[(i)]
For any
$\Set{\Space{D}_1, \Space{D}_2, ..., \Space{D}_s}
 \in P(\Classes)$,
$(\Abs{\Space{D}_1}, \Abs{\Space{D}_2}, ..., \Abs{\Space{D}_s}) \in P(a)$.

\item[(ii)]
For any
$b = (b_1, b_2, ..., b_s) \in P(a)$,
there exists
$\Set{\Space{D}_j} \in P(\Classes)$
such that
$b_j = \Abs{\Space{D}_j}$\;$(\Forall j)$.

\item[(iii)]
For any $\sigma \in L(a)$,
there exists
$\Set{\Space{D}_j} \in P(\Classes)$
which satisfies 
$\sigma(b) = \Abs{\tilde{\Space{D}}_b}$,
where $\tilde{\Space{D}}_b$ is defined by Eq. (\ref{eq:tildespacedb}).
\end{itemize}
\end{Lemma}

~\par
We define the set 
$P(\Classes, \sigma)$
of all partitions $\Set{\Space{D}_j}$ appearing in Lemma
\ref{lemma:papclasses} (iii).
For any $\sigma \in L(a)$ we have
\begin{gather}
P(\Classes) = \bigcup_{\sigma \in L(\Abs{\Classes})} P(\Classes, \sigma)
,\qquad
P(\Classes, \sigma) \neq \emptyset\quad(\Forall \sigma)
.
\end{gather}

\ITEMT{A number $F(a, \sigma)$ of a partial set fo Feynman graphs} :
A labeled Feynman graph $A \in \SetFeynmanGraphs_L(\Classes)$
is a set of connected Feynman graphs
$A = \Set{B_1, B_2, ..., B_s}$, $B_j \in
\SetFeynmanGraphs_{LC}(\Space{D}_j)$.
Then the set $\Set{\Space{D}_j}$ forms a partition of $\Classes$ :
$\Set{\Space{D}_j} \in P(\Classes)$.
As $P(\Classes)$ is classified by $\sigma \in L(a)$ 
into $P(\Classes, \sigma)$,
$\SetFeynmanGraphs_L(\Classes)$ is also classified 
into $\SetFeynmanGraphs_{L}(\Set{\Space{D}_j})$:
\begin{gather} \label{eq:sfgldset}
\SetFeynmanGraphs_L(\Classes)
= \sum_{\sigma \in L(\Abs{\Classes})}
  \sum_{\Set{\Space{D}_j} \in P(\Classes, \sigma)}
        \SetFeynmanGraphs_{L}(\Set{\Space{D}_j})
,\\ \label{eq:sfglsetp}
\SetFeynmanGraphs_{L}(\Set{\Space{D}_j})
:= \prod_{j} \SetFeynmanGraphs_{LC}(\Space{D}_j)
.
\end{gather}
Corresponding to $\SetFeynmanGraphs_{L}(\Set{\Space{D}_j})$,
we define a subgroup 
$\Gamma(\Set{\Space{D}_j})$ of $\Gamma(\Classes)$ by:
\begin{gather} \label{eq:sfglset}
\Gamma(\Set{\Space{D}_j})
:= \BigSetIn{\gamma \in \Gamma(\Classes)}{
    \gamma \SetFeynmanGraphs_{L}(\Set{\Space{D}_j})
    \subset \SetFeynmanGraphs_{L}(\Set{\Space{D}_j})}
.
\end{gather}
By this definition,
$(\Gamma(\Set{\Space{D}_j}),\; \SetFeynmanGraphs_{L}(\Set{\Space{D}_j}))$
is a permutation group.

For fixed $b \in M(a)$, $\sigma(b)$ is the number of 
$\Space{D}_j$
which satisfies $b = \Abs{\Space{D}_j}$.
We denote such $\Space{D}_j$ by
$\Space{D}_{b 1}, \Space{D}_{b 2}, ..., \Space{D}_{b \sigma(b)}$.
From Eq. (\ref{eq:sfglset}),
we find an element of
$\Gamma(\Set{\Space{D}_j})$
either keeps each set
$\SetFeynmanGraphs_{LC}(\Space{D}_{b i})$ 
invariant or permutes among graphs in
$\Set{\SetFeynmanGraphs_{LC}(\Space{D}_{b i})}_i$ 
of different $i$.
Since permutation groups 
($\Gamma(\Space{D}_{b i}),\; \SetFeynmanGraphs_{LC}(\Space{D}_{b i}))$ 
are isomorphic irrespective of
$i$, we have
\begin{gather} \label{eq:gammasimeqcomposition}
\Gamma(\Set{\Space{D}_j})
\simeq \prod_{b \in M(a)} 
   \Composition{S_{\sigma(b)}}{\Gamma(\Space{D}_{b 1})}
.
\end{gather}

For two partitions 
$\Set{\Space{D}_j}, \Set{\Space{D}'_j} \in P(\Classes, \sigma)$
there exists a permutation 
$\delta \in \Gamma(\Classes)$ such that 
$\Set{\Space{D}'_j} = \Set{\delta \Space{D}_j}$.
Since $\delta$ defines a renumbering of labels of labeled Feynman
graphs, we have
$\SetFeynmanGraphs_{LC}(\Space{D}_j') =
 \delta \, \SetFeynmanGraphs_{LC}(\Space{D}_j)$,
$\SetFeynmanGraphs_{L}(\Set{\Space{D}_j'}) =
 \delta \, \SetFeynmanGraphs_{L}(\Set{\Space{D}_j})$,
and
$\Gamma(\Set{\Space{D}_j'}) 
  = \delta \, \Gamma(\Set{\Space{D}_j}) \, \delta^{-1}$.
Because of these properties, the right-hand side of the following definition
is independent of selections of $\Set{\Space{D}_j}$ 
from $P(\Classes, \sigma)$ for given $a = \Abs{\Classes}$ and $\sigma$:
\begin{gather} \label{def:fasigma}
F(a, \sigma) := 
\Abs{\SetFeynmanGraphs_{L}(\Set{\Space{D}_j})/\Gamma(\Set{\Space{D}_j})}
\qquad(\Set{\Space{D}_j} \in P(\Classes, \sigma))
.
\end{gather}
Using Lemma \ref{lemman:burnside}, we obtain:
\begin{gather} \label{eq:fasstab}
F(a, \sigma) 
= 
\sum_{A \in \SetFeynmanGraphs_{L}(\Set{\Space{D}_j})}
\frac{\Abs{\Stab_{\Gamma(\Set{\Space{D}_j})}(A)}}{
      \Abs{\Gamma(\Set{\Space{D}_j})}}
.
\end{gather}

\ITEMT{Proof of Theorem 4.1}:

We prove the theorem in two steps:
\begin{gather} \label{eq:fafas}
F(a) = \sum_{\sigma \in L(a)} \; F(a, \sigma)
,\\ \label{eq:fafasb}
F(a, \sigma) = \prod_{c \in M(a)} \Binom{F_C(c)+\sigma(c)-1}{\sigma(c)}
.
\end{gather}

\Item
We first prove Eq. (\ref{eq:fafas}).

From Eq. (\ref{eq:sfgldset}) we have:
\begin{align}
\SetFeynmanGraphs_L(\Classes) / \Gamma(\Classes) &
= \sum_{\sigma \in L(\Abs{\Classes})} 
  \sum_{\Set{\Space{D}_j} \in P(\Classes, \sigma)}
  \SetFeynmanGraphs_{L}(\Set{\Space{D}_j}) / \Gamma(\Classes) 
.
\end{align}
This relation is among $\Gamma(\Classes)$-equivalence classes.
For fixed $\sigma \in L(\Abs{\Classes})$ and for all 
$\Set{\Space{D}_j} \in P(\Classes, \sigma)$,
sets $\SetFeynmanGraphs_{L}(\Set{\Space{D}_j})$ are 
$\Gamma(\Classes)$-equivalent
and all
$\Abs{\SetFeynmanGraphs_{L}(\Set{\Space{D}_j}) / \Gamma(\Classes)}$
have the same value.
We fix an arbitrary element $\Set{\Space{D}_j}$ of 
$P(\Classes, \sigma)$.
We have
\begin{align*}
F(a) &
= \Abs{\SetFeynmanGraphs_L(\Classes) / \Gamma(\Classes)}
\\ &
= \sum_{\sigma \in L(\Abs{\Classes})} 
  \sum_{\Set{\Space{D}'_j} \in P(\Classes, \sigma)}
  \Abs{\SetFeynmanGraphs_{L}(\Set{\Space{D}'_j}) / \Gamma(\Classes)}
\\ &
= \sum_{\sigma \in L(\Abs{\Classes})} 
  \Abs{P(\Classes, \sigma)} \;
  \Abs{\SetFeynmanGraphs_{L}(\Set{\Space{D}_j}) / \Gamma(\Classes)}
\end{align*}
Let us take
$A \in \SetFeynmanGraphs_{L}(\Set{\Space{D}_j})$.
There are 
$\Abs{\Gamma(\Set{\Space{D}_j}) A}$ 
equivalent graphs in 
$\SetFeynmanGraphs_{L}(\Set{\Space{D}_j})$,
and $\Abs{\Gamma(\Classes) A}$ equivalent ones in 
$\SetFeynmanGraphs_{L}(\Classes)$.
We obtain
\begin{gather*}
\frac{\Abs{\Gamma(\Classes) A}}{\Abs{\Gamma(\Set{\Space{D}_j}) A}}
= \Abs{P(\Classes, \sigma)}
.
\end{gather*}
Since $\Stab_{\Gamma(\Classes)}(A) \subset \Gamma(\Set{\Space{D}_j})$
by Eq. (\ref{eq:sfglset}),
\begin{gather}
\Stab_{\Gamma(\Classes)}(A) =
\Stab_{\Gamma(\Set{\Space{D}_j})}(A)
.
\end{gather}
We obtain
using Eq. (\ref{eq:orbitstab})
\begin{align*}
\Abs{P(\Classes, \sigma)} &
= \frac{\Abs{\Gamma(\Classes)}}{\Abs{\Stab_{\Gamma(\Classes)}(A)}}
  \frac{\Abs{\Stab_{\Gamma(\Set{\Space{D}_j})}(A)}}{
        \Abs{\Gamma(\Set{\Space{D}_j})}}
= \frac{\Abs{\Gamma(\Classes)}}{\Abs{\Gamma(\Set{\Space{D}_j})}}
.
\end{align*}
Using Lemma \ref{lemman:burnside}, we obtain:
\begin{align*}
F(a) &
= \sum_{\sigma \in L(\Abs{\Classes})} 
  \frac{\Abs{\Gamma(\Classes)}}{\Abs{\Gamma(\Set{\Space{D}_j})}}
  \Abs{\SetFeynmanGraphs_{L}(\Set{\Space{D}_j}) / \Gamma(\Classes)}
\\ &
= \sum_{\sigma \in L(\Abs{\Classes})} 
  \frac{1}{\Abs{\Gamma(\Set{\Space{D}_j})}}
  \sum_{A \in \SetFeynmanGraphs_{L}(\Set{\Space{D}_j})}
     \Abs{\Stab_{\Gamma(\Classes)}(A)}
\\ &
= \sum_{\sigma \in L(\Abs{\Classes})} 
  \frac{1}{\Abs{\Gamma(\Set{\Space{D}_j})}}
  \sum_{A \in \SetFeynmanGraphs_{L}(\Set{\Space{D}_j})}
     \Abs{\Stab_{\Gamma(\Set{\Space{D}_j})}(A)}
.
\end{align*}
Now Eq. (\ref{eq:fafas}) is obtained.

\Item
We next prove Eq. (\ref{eq:fafasb}).
We classify 
elements of $\Set{\Space{D}_j}$ by $b \in M(a)$.
Let us fix an element $\Space{D}_b \in \tilde{\Space{D}}_b$,
where $\tilde{\Space{D}}_b$ is defined by Eq. (\ref{eq:tildespacedb}).
When this classification is applied to 
Eqs. (\ref{eq:sfglsetp})
and (\ref{eq:gammasimeqcomposition})
we obtain:
\begin{align} \label{eq:dividefl}
\SetFeynmanGraphs_{L}(\Set{\Space{D}_j}) &
= \prod_{b \in M(a)} 
   \SetFeynmanGraphs_{L}(\tilde{\Space{D}}_b)
,&
\SetFeynmanGraphs_{L}(\tilde{\Space{D}}_b) &
=
\prod_{\Space{D} \in \tilde{\Space{D}}_b}
\SetFeynmanGraphs_{LC}(\Space{D}) 
,\\ \label{eq:dividegd}
\Gamma(\Set{\Space{D}_j}) &
= \prod_{b \in M(a)} 
  \Gamma(\tilde{\Space{D}}_b) 
,&
\Gamma(\tilde{\Space{D}}_b) &
\simeq
   \Composition{S_{\sigma(b)}}{\Gamma(\Space{D}_{b})}
.
\end{align}
Let $A \in \SetFeynmanGraphs_{L}(\tilde{\Space{D}}_b)$,
$\gamma \in \Gamma(\tilde{\Space{D}}_{b'})$ and $b \neq {b'}$.
Then $\gamma$ keeps each element of $\tilde{\Space{D}}_b$ invariant.
This means $\gamma A = A$ and then
\begin{align}
\Stab_{\Gamma(\Set{\Space{D}_j})}(A) &
= \Stab_{\Gamma(\tilde{\Space{D}}_b)}(A) \;
  \prod_{{b'} \neq b} \Gamma(\tilde{\Space{D}}_{b'})
, \\
\frac{\Abs{\Stab_{\Gamma(\Set{\Space{D}_j})}(A)}}{
      \Abs{\Gamma(\Set{\Space{D}_j})}} &
= 
\frac{\Abs{\Stab_{\Gamma(\tilde{\Space{D}}_b)}(A)}}{
      \Abs{\Gamma(\tilde{\Space{D}}_b)}}
.
\end{align}
Eq. (\ref{eq:fasstab}) becomes
\begin{align*}
F(a, \sigma) &
= \prod_{b \in M(a)} 
  \sum_{A \in \SetFeynmanGraphs_{L}(\tilde{\Space{D}}_b)}
\frac{\Abs{\Stab_{\Gamma(\Set{\Space{D}_j})}(A)}}{
      \Abs{\Gamma(\Set{\Space{D}_j})}}
\\ & 
= \prod_{b \in M(a)} 
  \sum_{A \in \SetFeynmanGraphs_{L}(\tilde{\Space{D}}_b)}
\frac{\Abs{\Stab_{\Gamma(\tilde{\Space{D}}_b)}(A)}}{
      \Abs{\Gamma(\tilde{\Space{D}}_b)}}
\\ & \label{eq:fasbyfix1}
= 
\frac{1}{\Abs{\Gamma(\Set{\Space{D}_j})}}
\prod_{b \in M(a)} 
   \sum_{\gamma \in \Gamma(\tilde{\Space{D}}_b)}
   \Abs{\Fix_{\SetFeynmanGraphs_{L}(\tilde{\Space{D}}_b)}(\gamma)}
.
\end{align*}

We calculate
$\Abs{\Fix_{\SetFeynmanGraphs_{L}(\tilde{\Space{D}}_b)}(\gamma)}$
in a similar way as in the proof of Lemma \ref{lemma:wreathcycle}.
Let $B = (B_1, B_2, ..., B_{\sigma(b)}) 
\in \SetFeynmanGraphs_{L}(\tilde{\Space{D}}_b)$.
A permutation
$\gamma \in \Gamma(\tilde{\Space{D}}_b)$ can be
expressed by
$\gamma = (\rho, \xi)
 \in \Composition{S_{\sigma(b)}}{\Gamma(\Space{D}_{b})}$,
$\rho \in S_{\sigma(b)}$, 
$\xi \in \Map(J_{\sigma(b)}, \Gamma(\Space{D}_{b}))$.
The action of $\gamma$ is
\begin{gather}
\gamma B_i = (\rho, \xi) B_i = \xi(\rho i) B_{\rho i}
.
\end{gather}
Repeating application of $\gamma$, we obtain
\begin{gather}
\gamma^k B_i = \xi^{(k)}(i) B_{\rho^k i}
,\\
\xi^{(k)}(i) 
:=  \xi(\rho^{k} i) \cdots \xi(\rho^{2} i) \xi(\rho i)
.
\end{gather}
When $B$ belongs to
$\Fix_{\SetFeynmanGraphs_{L}(\tilde{\Space{D}}_b)}(\gamma)$,
$\gamma B_i = B_i$ holds for all $i$.
We fix $e \in \Cycle(\rho)$ and $i_0 \in e$.
We obtain $\rho^{\Abs{e}} i_0 = i_0$ and
$\gamma^{\Abs{e}} B_{i_0} = \xi^{(\Abs{e})}(i_0) B_{i_0} = B_{i_0}$.
With permutation $\xi_e := \xi^{\Abs{e}}(i_0) \in \Gamma(\Set{\Space{D}_j})$,
we find $B_{i_0} \in
\Fix_{\SetFeynmanGraphs_{LC}(\Space{D}_b)}(\xi_e)$.
Condition $i \in e$ is equivalent to that
there exists integer $u$ such that $i = \rho^u i_0$.
As
$B_{i} = \gamma^u B_{i_0} 
= \xi^{(u)}(i_0) B_{\rho^{u} i_0}$,
all elements of $B$ is determined by $B_{i_0}$.
Thus we can calculate
$\Abs{\Fix_{\SetFeynmanGraphs_{L}(\tilde{\Space{D}}_b)}((\rho,\sigma))}$
by counting 
$\Abs{\Fix_{\SetFeynmanGraphs_{LC}(\Space{D}_b)}(\xi_e)}$ for all
$e \in \Cycle(\rho)$:
\begin{gather}
\Abs{\Fix_{\SetFeynmanGraphs_{L}(\tilde{\Space{D}}_b)}((\rho,\sigma))}
= \prod_{e \in \Cycle(\rho)}
   \Abs{\Fix_{\SetFeynmanGraphs_{LC}(\Space{D}_{b})}(\xi_e)}
.
\end{gather}
Now we have:
\begin{align*}
F(a, \sigma) &
=   \frac{1}{\Abs{\Gamma(\Set{\Space{D}_j})}}
  \prod_{b \in M(a)} 
    \sum_{(\rho, \xi) \in \Gamma(\tilde{\Space{D}}_b)}
    \prod_{e \in \Cycle(\rho)}
     \Abs{\Fix_{\SetFeynmanGraphs_{LC}(\Space{D}_{b})}(\xi_e)}
.
\end{align*}
Since 
$\Gamma(\tilde{\Space{D}}_b) 
 \simeq \Composition{S_{\sigma(b)}}{\Gamma(\Space{D}_b)}$,
$\xi$ is summed over 
$\Map(J_{\sigma(b)}, \Gamma(\Space{D}_{b})) \simeq 
 \Gamma(\Space{D}_{b})^{\sigma(b)}$.
When $\xi$ moves on this range,
the value of $\xi_e$ moves over whole $\Gamma(\Space{D}_{b})$.
Thus we obtain in a similar way in the
proof of Lemma \ref{lemma:zetaoncx}:
\begin{align*}
F(a, \sigma) &
= \frac{1}{\Abs{\Gamma(\Set{\Space{D}_j})}}
   \prod_{b \in M(a)} 
    \sum_{\rho \in S_{\sigma(b)}}
    \Abs{\Gamma(\Space{D}_b)}^{\sigma(b)-\Abs{\Cycle(\rho)}}
\\ & \quad \times
    \prod_{e \in \Cycle(\rho)}
    \sum_{\xi_e \in \Gamma(\Space{D}_b)}
    \Abs{\Fix_{\SetFeynmanGraphs_{LC}(\Space{D}_{b})}(\xi_e)}
\end{align*}
From Lemma \ref{lemman:burnside}, the number of
connected unlabeled graphs is expressed by:
\begin{align}
F_C(b) &
= \Abs{\SetFeynmanGraphs_C(\Space{D}_b)}
= \frac{1}{\Abs{\Gamma(\Space{D}_b)}}
    \sum_{\xi_e \in \Gamma(\Space{D}_b)}
    \Abs{\Fix_{\SetFeynmanGraphs_{LC}(\Space{D}_{b})}(\xi_e)}
.
\end{align}
Using this equation we obtain:
\begin{align*}
F(a, \sigma) &
= \frac{1}{\Abs{\Gamma(\Set{\Space{D}_j})}}
   \prod_{b \in M(a)} 
    \sum_{\rho \in S_{\sigma(b)}}
    \Abs{\Gamma(\Space{D}_b)}^{\sigma(b)-\Abs{\Cycle(\rho)}}
\\ & \qquad \times
    \Bigl(\Abs{\Gamma(\Space{D}_b)} \; F_C(b)\Bigr)^{\Abs{\Cycle(\rho)}}
\\ &
= \frac{1}{\Abs{\Gamma(\Set{\Space{D}_j})}}
   \prod_{b \in M(a)} 
    \Abs{\Gamma(\Space{D}_b)}^{\sigma(b)}
    \sum_{\rho \in S_{\sigma(b)}}
    F_C(b)^{\Abs{\Cycle(\rho)}}
.
\end{align*}
We prove the following lemma.

\begin{Lemma}
For positive integers $n$ and $a$,
\begin{gather} \label{eq:incan}
\frac{1}{n!} \sum_{\rho \in S_n} a^{\Abs{\Cycle(\rho)}}
= \Binom{a + n - 1}{n}
.
\end{gather}
\end{Lemma}

\begin{proof}
Let us consider $m := \Abs{\Map(J_n, J_a)/S_n \times 1}$.
$\Map(J_n, J_a)$ represents all the ways of putting 
$1, 2, ..., a$ into $n$ boxes,
and $\Map(J_n, J_a)/S_n \times 1$ is equivalence classes of ignoring
difference of boxes.
Then $m$ is the number of combinations of taking $n$ 
from $a$ objects with repetition and then
\begin{gather*}
\Abs{\Map(J_n, J_a)/S_n \times 1} = \Binom{a + n - 1}{n}
.
\end{gather*}
On the other hand from Lemma
\ref{lemman:burnside} we obtain
\begin{align*}
\Abs{\Map(J_n, J_a)/S_n \times 1} 
= \frac{1}{\Abs{S_n}} \sum_{\rho \in S_n} \Abs{\Fix_{\Map(J_n, J_a)}(\rho)}
.
\end{align*}
For $f \in \Fix_{\Map(J_n, J_a)}(\rho)$, $f$ has a single value
on each cycle of $\rho$.
As the converse is also true, 
$\Fix_{\Map(J_n, J_a)}(\rho)$ is equivalent to 
$\Map(\Cycle(\rho), J_a)$.
Thus we obtain
\begin{align*}
\Abs{\Fix_{\Map(J_n, J_a)}(\rho)} = a^{\Abs{\Cycle(\rho)}}
.
\end{align*}
Now we obtained Eq. (\ref{eq:incan}).
\end{proof}

Using this lemma we obtain:
\begin{align*}
F(a, \sigma) &
= \frac{1}{\Abs{\Gamma(\Set{\Space{D}_j})}}
   \prod_{b \in M(a)} 
    \Abs{\Gamma(\Space{D}_b)}^{\sigma(b)}
    \sigma(b)!\;
    \Binom{F_C(b) + \sigma(b) - 1}{\sigma(b)}
.
\end{align*}
Form Eq. (\ref{eq:dividegd}) we have
\begin{align*}
\Abs{\Gamma(\Set{\Space{D}_j})} 
=
\prod_{b \in M(a)} 
\Abs{\Gamma(\tilde{\Space{D}}_b)} 
=
   \prod_{b \in M(a)} 
    \sigma(b)!\; \Abs{\Gamma(\Space{D}_b)}^{\sigma(b)}
,
\end{align*}
and we finally obtain Eq. (\ref{eq:fafasb}).
Now Theorem \ref{theorem:allfromconnected} is proved.

\NEWPAGE


\end{document}